\documentclass[A4,11pt]{article}
\usepackage[utf8]{inputenc}
\usepackage{amsmath,amssymb}
\usepackage{mathtools}
\usepackage{bbm}
\usepackage{algorithm2e}
\usepackage[utf8]{inputenc}
\usepackage{graphicx}
\usepackage{booktabs}
\usepackage{pdflscape}
\usepackage{multirow}
\usepackage{caption}
\usepackage{subcaption}
\usepackage{relsize}
\usepackage{graphicx}
\usepackage{float}
\usepackage{tikz}

\usepackage{natbib}
\usepackage{enumerate}
\usepackage{hyperref}

\newtheorem{theorem}{Theorem}

\newtheorem{lemma}{Lemma}

\newtheorem{assumption}{Assumption}

\newcommand{\paperurl}{\href{https://github.com/CarrThomas/NegativeWeights/tree/main/Draft}{Latest Version}}

\graphicspath{{Figures/}}

\title{Estimating Local Average Treatment Effects Under Weak Monotonicity}
\author{Thomas Carr\thanks{I am grateful to Vincent Han, Toru Kitagawa, Sami Stouli, and Weining Wang for their advice and support when writing this paper.}}
\date{\today}
\begin{document}

\maketitle

\vspace{-1cm}

\begin{center} \paperurl \end{center}

\vspace{0.5cm}

\begin{abstract}
    Weak monotonicity arises when monotonicity holds conditional on observable covariates. Both compliers, who are induced to opt in to treatment by the instrument, and defiers, who are induced to opt out, can be present, but each observable group can include only one of the two. In this case, the instrumental variable still identifies a local average treatment effect, but conventional two-stage least squares does not consistently estimate it. An oracle with knowledge of the observable characteristics of defiers can correct the two-stage least squares estimator by reversing the ordering of the instrument for defiers. I propose a feasible version of this estimator where estimated treatment probabilities are used to classify observable groups as compliers or defiers. I adopt a flexible semiparametric specification for the treatment probability and show that this does not slow the convergence rate of the estimator. I characterise the feasible estimator's asymptotic distribution and establish conditions under which it is asymptotically equivalent to an oracle estimator with knowledge of complier and defier groups. I provide a consistent estimator for the standard error of the feasible estimator, enabling inference. I evaluate the finite sample properties of the feasible estimator by simulation, and find that it can outperform the oracle estimator in terms of mean squared error for some data generating processes. I apply the estimator to the data of \citet{Card1993}. Compared to conventional two-stage least squares estimates, the point estimates obtained by our estimator differ in sign and are insignificant. These results suggest that the instrument of \citet{Card1993} is weak.
\end{abstract}

\section{Introduction}

Instrumental variable designs are common in causal inference. \citet{Blandhol_LATE_2026} find 122 papers using instrumental variables across five journals from 2000 to 2018. These papers address a wide variety of topics. \citet{bleakley2004language} studies the effect of English proficiency on earnings, \citet{Dinkelman2011} the effect of electrification on employment, and \citet{ananat2011wrong} the relationship between racial segregation and poverty. Many of these papers employ the two-stage least squares (TSLS) estimator. \citet{Blandhol_etal_2022} report that it is used in 112 of these 122 papers. When treatment effects are heterogeneous, the causal interpretation of the TSLS estimand rests on the \citet{imbensangrist} monotonicity assumption, which restricts the relationship between the instrument and the variable of interest (treatment). 
%This imposes a form of uniformity on the relationship between the instrument and the variable of interest (treatment). 
%If the instrument makes any individual more likely to take the treatment, then it must make no individual less likely to take the treatment. 
In settings with observable covariates this requires that, for each covariate value, there can exist either compliers who are encouraged to take treatment by the instrument, or defiers who are discouraged. Both compliers and defiers are permitted, as long as their observable characteristics differ. 
%As long as their covariate values differ, the instrument may encourage some individuals to take the treatment and discourage others. \citet{sloczynski2026lineariv} christens this `weak monotonicity', and shows that the workhorse TSLS specification estimates a causal effect only under `strong monotonicity'. strong monotonicity requires that if any individual is encouraged to take treatment by the instrument, then no individual can be discouraged, regardless of differences in covariate values. 
\citet{sloczynski2026lineariv} christen this `weak monotonicity', and shows that the standard TSLS specification only estimates a causal effect under `strong monotonicity'. Strong monotonicity categorically rules out the existence of both compliers and defiers, regardless of any difference in observable characteristics. This is a stringent requirement. Consider research designs that exploit the random assignment of judges who differ in sentencing rates. Strong monotonicity requires that if one judge is stricter than another on average, then they must be stricter for all observable case types. On the other hand, weak monotonicity allows the relative strictness of judges to vary over observable case types. Although weak monotonicity is less restrictive, estimators designed for this case are currently lacking. In this paper, I address this gap by building on \citet{sloczynski2026lineariv} and developing an easy-to-implement estimator for local average treatment effects under weak monotonicity.  

The conventional TSLS specification fails under weak monotonicity due to misspecification. \citet{heckmanvytlacil05} show that the TSLS estimand can be represented as a weighted sum of treatment effects, and that the weights are nonnegative only if the first stage accurately approximates the instrument's effect on the probability of taking treatment (propensity score).\footnote{\citet{heckmanvytlacil05} consider the case with covariates held fixed.  \citet{Kolesar_2013} shows that this continues to hold for the TSLS estimand with many covariate values.} Specifically, whenever the instrument's effect on the propensity score is positive, it must have a positive effect in the TSLS first stage. Similarly, whenever the instrument's effect on the propensity score is negative, it must have a negative effect in the TSLS first stage. \citet{sloczynski2026lineariv} points out that the standard TSLS specification omits covariate-instrument interactions. In doing so, it imposes that the instrument's effect in the TSLS first stage is either everywhere positive or everywhere negative. Under weak monotonicity, there is a group of `switchers' including all compliers and defiers whose treatment decisions are affected by the instrument, and the instrument's effect on the propensity score is determined by the type of switcher. The instrument has a positive effect on the propensity score for covariate values where switchers are compliers and a negative effect for covariate values where they are defiers. With both switcher types present, a TSLS first-stage which omits interactions fails to accurately approximate the instrument's effect on the propensity score, leading to negative weights.

This form of misspecification suggests a simple correction. Consider an oracle with knowledge of the switcher type for each covariate value. Such an oracle could correct the TSLS first stage by multiplying by $-1$ for defier covariate values. Intuitively, since defiers for an instrument $Z$ are compliers for the instrument $-Z$, this transformation constructs an instrument such that all switchers are compliers. \citet{sloczynski2026lineariv} dubs this the `reordered IV estimation', and shows that the population oracle estimand is a weighted average of treatment effects with nonnegative weights. However, the development of a feasible estimator and the investigation of its properties is left to future work. 

I construct a feasible reordered IV estimator. Although switcher type is not directly observable, it can be inferred from the propensity score's response to variation in the instrument. Hence, I use an estimated propensity score function to classify switchers as compliers or defiers, then proceed as in the oracle estimator. I show conditions under which this feasible reordered IV estimator is asymptotically equivalent to the oracle estimator. A simple mechanism underlies this result. The feasible and oracle estimands may both be expressed as weighted averages of conditional local average treatment effects. In both cases, the magnitude of weights increases with the magnitude of the instrument's effect on the propensity score. The two estimands differ when the feasible estimator misclassifies switchers, and switchers are hardest to classify when the instrument's effect on the propensity score is small. This means that, asymptotically, classification mistakes are concentrated in covariate values which receive small weights in both estimands. The difference between the two is then negligible. 

The feasible estimator classifies switchers based on the estimated effect of the instrument on the propensity score. However, only the sign of the estimated effect matters, its magnitude is irrelevant. If the estimated effect is positive, switchers are classified as compliers. If it is negative, they are classified as defiers. I leverage this to simplify estimation. I specify the propensity score as a strictly increasing, nonparametric transformation of a linear index. This semiparametric specification is more flexible than a parametric model, and this flexibility normally comes at the cost of slower convergence. However, as strictly increasing transformations do not affect rank, switchers can be classified using only the parameters of the linear index, which can be estimated at the $\sqrt{n}$ rate. I propose estimating these parameters using the maximum rank correlation estimator of \citet{han1987non}. This approach does not estimate the nonparametric function, allowing us to sidestep bandwidth selection. 

% When the number of covariates cells relative to observations is large or there are continuous covariates, this approach is not feasible. In this case, I propose a semiparametric plug-in estimator. A key insight is that only the sign of the change in propensity score is relevant. I assume that the propensity score can be written as a nonparametric transformation of a linear index. I show that this holds if the random assignment assumption of \citet{imbensangrist} is strengthened and an additional functional form restriction is imposed. As monotonic transformations do not affect rank, I need only estimate the parameters of the linear index. I propose estimating them using the maximum rank correlation estimator of \citet{han1987non}. I then use the fitted value values as a plug-in to correct the two-stage least squares estimator. I prove $\sqrt{n}$ consistency and asymptotic normality of this estimator. 

I prove that feasible reordered IV with semiparametric switcher classification is oracle equivalent, $\sqrt{n}$ consistent, and asymptotically normal. To enable inference, I develop an estimator of its asymptotic standard error. I characterise the finite sample properties of our estimator through a simulation exercise. I consider two processes. The first is specified such that weak monotonicity holds, and the proportions of compliers and defiers are similar. For the second, strong monotonicity holds, but compliers account for only a small fraction of the population. Comparing the feasible and oracle estimators, consistent with our theoretical results, their sampling distributions converge as the sample size increases. In smaller sample sizes, the feasible estimator tends to be slightly more biased than the oracle estimator, but the variance of its sampling distribution is much smaller. This leads the feasible estimator to outperform the oracle in terms of mean squared error. I implement the estimator using the data of \citet{Card1993}, and compare it with conventional two-stage least squares. While the two-stage least squares estimates are stable across specifications and in some cases statistically significant, the feasible reordered IV estimates are unstable and never significant. 

\subsection{Related Literature}

This paper builds closely on \citet{sloczynski2026lineariv}, which defines weak monotonicity and proposes the reordered IV estimator. More generally, this paper contributes to the literature on the estimation of local average treatment effects using instrumental variables. \citet{imbensangrist} propose the monotonicity assumption and show the weighted average representation of the asymptotic TSLS estimand. \citet{angristimbens1995} extend this result from binary to multivalued treatments. \citet{vytlacil} demonstrates that the identifying assumptions of \citet{imbensangrist} imply and are implied by a generalised selection model. Building on this, \citet{heckman_vytlacil_2001, heckmanvytlacil05} show how instrumental variables can identify quantities other than the local average treatment effect. \citet{Kolesar_2013} compares instrumental variable estimators in the context of the heterogeneous treatment effect model with covariates, and derives conditions under which the TSLS estimated corresponds to a weighted average of treatment effects, More recently, \citet{Blandhol_LATE_2026} show that the rich covariates assumption of \citet{Kolesar_2013} is unlikely to hold in practice and advocate using more flexible estimators in place of TSLS, such as the double debiased estimators proposed in \citet{chernozhukov2018double} and
\citet{singh2024double}.

A second related strand of the literature focuses on weakening the \citet{imbensangrist} monotonicity assumption. This includes \citet{klein2010heterogeneous}, \citet{dechaisemartin}, \citet{small2017instrument}, and \citet{dahl2023never}. These papers focus on the setting without covariates, so the distinction between weak and strong monotonicity is irrelevant. \citet{klein2010heterogeneous} considers random departures from monotonicity in the form of  independent idiosyncratic perturbations to the relationship between the instrument and treatment, and characterises the resulting bias in estimates of local average treatment effects. \citet{dechaisemartin} shows that a local average treatment effect is still identified in the presence of defiers as long as the distribution of compliers over treatment effects nests the distribution of defiers. \citet{small2017instrument} proposes the stochastic monotonicity assumption, where responses to the instrument are idiosyncratic, but units have unobservable types and monotonicity holds on average for each type. \citet{dahl2023never} assumes that compliers and defiers are both present, but only one type is present at each point in the potential outcome distribution. This is analogous to weak monotonicity, with switcher type distinguished by potential outcomes rather than covariates. Although potential outcomes are not directly observable, under the assumptions of \citet{dahl2023never} switcher type is identified by the joint distribution of outcomes and treatments conditional on the instrument. \citet{dahl2023never} estimate a local average treatment effect by direct integration of nonparametric estimates of these distributions. 

Outside of the instrumental variable literature, this paper is closely related to \citet{semenova2025generalized}, which studies the  \citet{Lee2009Bounds} bounds for average treatment effects. These bounds apply when treatment affects sample participation as well as the outcome. They are obtained under a monotonicity assumption: treatment either encourages all units to participate in the sample or discourages all units. \citet{semenova2025generalized} generalises this assumption by allowing treatment to encourage and discourage sample participation, but never both for individuals with same observable characteristics. This assumption is analogous to weak monotonicity. \citet{semenova2025generalized} proposes an estimator that combines debiased estimates of bounds for different covariate values with an estimate of switcher type. The key difference between \citet{semenova2025generalized} and this paper is the target. The \citet{Lee2009Bounds} bounds related to the average treatment effect for always-takers: those who would participate in the sample irrespective of their assigned treatment. In contrast, I target the average treatment effect for switchers. The change in target leads to an estimator with different asymptotic properties.  

% \citet{park2024debiased}

The remainder of the paper proceeds as follows. Section \ref{sec:basic idea} introduces the reordered IV estimator, and provides a simple example to illustrate its properties. Section \ref{sec:general case} develops the estimator with semiparametric classification of switchers. Section \ref{sec:monte carlo} presents a simulation exercise, Section \ref{sec:application} contains an application to the data of \citet{Card1993}, Section \ref{sec:conclusion} briefly concludes. 

\textbf{Notation:} Capital letters denote random quantities, and lower case letters denote fixed values: $X = x$ corresponds to the event that random variable $X$ takes value $x$. $|\cdot|$ and  $||\cdot||$ denote the absolute value and Euclidean norms. A $T$ superscript signifies the transpose. For brevity, I refer to a group of individuals who share the same observable characteristics as a covariate stratum, and multiple groups as covariate strata. 

\section{Negative Weights and Reordered IV}\label{sec:basic idea}

This section is divided into four parts. The first summarises known results regarding compliers and defiers. The second introduces the reordered IV estimator. The third sketches its asymptotic distribution with a generic propensity score estimator. The fourth presents a simple example to illustrate the properties of reordered IV. 

\subsection{Switchers, Compliers, and Defiers}\label{sec:types}
 
Let $Y \in \mathcal{Y}$ be a scalar outcome variable, $D \in \{0, 1\}$ be a scalar binary treatment variable, $Z \in \{0, 1\}$ be a scalar binary instrumental variable, and $X \in \mathcal{X} \subset \mathbb{R}^{d_x}$ be a length $d_x \geq 1$ vector of covariates including a constant. $D(z)$ denotes a potential treatment choice given $Z = z$. That is, $D(z)$ is the treatment choice that would be observed if a unit were exogenously assigned the instrument value $Z = z$. Similarly, $Y(d,z)$ denotes a potential outcome given $D = d$ and $Z = z$. I adopt the \citet{imbensangrist} identifying assumptions.

\begin{assumption} \label{assumption:LATE identifying assumptions}
\textbf{\citet{imbensangrist} Identifying Assumptions}
\begin{enumerate}[(\roman*)]
    \item \textit{Instrument exclusion}: $\Pr(Y(d,1) = Y(d,0)|X = x) = 1$ for any $x$.
\item \textit{Random assignment}: $(Y(1), Y(0), D(1), D(0)) \perp \! \! \!\perp Z|X$. 
\item \textit{Monotonicity}: Given $X = x$, either $D(1) \geq D(0)$ or $D(0) \geq D(1)$ with probability one.  
\end{enumerate}
\end{assumption}

 I define `switchers'\footnote{I am grateful to Sami Stouli for suggesting this terminology.} to be units whose potential treatment choice is affected by the instrumental variable in the sense that $D(1) \neq D(0)$. All switchers are either compliers or defiers. For compliers, $D(1) > D(0)$. For defiers, $D(0) > D(1)$. Any unit that is not a switcher is either an always taker ($D(0) = D(1) = 1$) or a never taker ($D(0) = D(1) = 0$).  
 
 Under Assumption \ref{assumption:LATE identifying assumptions}, the proportion of switchers and their type (compliers or defiers) for each $X$ is identified. Let $p(x,z)$ be the propensity score 
 \begin{equation}
     p(x,z) = \Pr(D = 1|X = x, Z = z) = E[D|X = x, Z = z].
 \end{equation}
 Following \citet{imbensangrist},  
 \begin{equation}\label{eq:propensity score difference}
     p(x,1) - p(x,0) = E[D(1)|X = x] - E[D(0)|X =x] = s(X)\Pr(D(1) \neq D(0)|X = x),
 \end{equation}
 where $s(X)$ is 
 \begin{equation*}
     s(X) = \begin{cases}
         1 & p(x,1) - p(x,0) \geq 0, \\
         -1 & p(x,1) - p(x,0) < 0. 
     \end{cases}
 \end{equation*} 
 Assumption \ref{assumption:LATE identifying assumptions} (iii) implies that if $\Pr(D(1) > D(0)|X = x) > 0$ then $\Pr(D(0) > D(1)|X = x) = 0$, and vice versa. Hence, $s(X)$ delineates whether the switchers for the covariate stratum $X = x$ are compliers or defiers. $\Pr(D(1) \neq D(0)|X)$ is the magnitude of $p(X,1) - p(X,0)$, and corresponds to the proportion of switchers. 

 \citet{vytlacil} shows that the \citet{imbensangrist} identifying assumptions imply that a selection model of the following form holds for $X = x$
 \begin{align}\label{eq:vytlacil type selection model}
     D = \mathbbm{1}\{\alpha_x + \delta_x Z \geq V_x \} && V_x\perp \! \! \! \perp Z|X = x,
 \end{align}
 $\alpha_x$ and $\delta_x$ are constants common to all units with $X = x$, and $V_x$ is a unit specific random variable.  It follows that the propensity score can be expressed as $p(x,z) = F_{V_x}(\alpha_x + \delta_x z)$, and $s(X) = 2\mathbbm{1}\{\delta_x > 0\} - 1$. 

 In the context of the selection model \eqref{eq:vytlacil type selection model}, $\alpha_x + \delta_x z$ is the payoff from taking treatment, and $V_x$ as a unit specific treatment cost. Switchers at $X = x$ are compliers if the instrument increases their net payoff from treatment, and they are defiers if it decreases their net payoff. Both compliers and defiers are present if there exist covariate strata where the instrument makes treatment more attractive, and covariate strata where it makes treatment less attractive. 

 An alternative interpretation follows from \citet{dechaisemartin}. Suppose there are many underlying types, with each type characterised by their treatment effect. \citet{dechaisemartin} shows that Assumption \ref{assumption:LATE identifying assumptions} (iii) can be weakened to the assumption that either there are more compliers than defiers of each type, or there are more defiers than compliers. In this case, there are compliers and defiers for all values of $X$, and $p(x,1) - p(x,0)$ measures the net mass of compliers. Variation in $s(X)$ implies that there are some values of $x$ with more compliers than defiers, and some with more defiers than compliers. 
 
\subsection{Reordered IV}

Consider the two-stage least squares specification
\begin{align}
    &D =  Z \delta + X^T \alpha +  \varepsilon, \label{eq:TSLS specification}\\
    &Y = D\tau + X^T \beta + u. \notag
\end{align}
Given this specification, the population estimand $\tau_{tsls}$ may be written as 
\begin{equation} \label{eq:tsls estimand}
    \tau_{tsls} = \frac{E[Y(Z - L[Z|X=x])]}{E[D(Z - L[Z|X = x])]},
\end{equation}
where $L[Z|X]$ denotes the population linear projection of $Z$ on $X$
\begin{equation*}
    L[Z|X] = X^{T}\gamma \quad \text{with} \quad \gamma = \text{argmin}_{\gamma} E[(Z - X^T \gamma)^2]
\end{equation*}
 Following \citet{Kolesar_2013}, I impose the restriction that $L[Z|X]$ coincides with the conditional expectation of $Z$. \citet{Blandhol_LATE_2026} refer to this assumption as `rich covariates'.

\begin{assumption}[Rich Covariates]\label{Kolesar restrictions} 
$L[Z|X = x] = E[Z|X = x]$.
% $\left.\right.$
% \begin{enumerate}[(i)]
%     \item $L[Z|X] = E[Z|X]$.
%     \item $s(X)$ is constant.
% \end{enumerate}
\end{assumption}

% Assumption \ref{Kolesar restrictions} (i) imposes that the conditional expectation of the instrument is a linear function of the covariates. \citet{Blandhol_LATE_2026} refer to this as `rich covariates'. Assumption \ref{Kolesar restrictions} (ii) imposes that all switchers are of the same type. \citet{sloczynski2026lineariv} christens this `strong monotonicity'. Intuitively, the two-stage least squares specification \eqref{eq:TSLS specification} imposes that the effect of $Z$ on $D$ is monotonic. If this is not the case and there are both compliers and defiers, then the specification is wrong. 

% I accept Assumption \ref{Kolesar restrictions} (i) and focus on (ii). 

\citet{sloczynski2026lineariv} shows that, under Assumptions \ref{assumption:LATE identifying assumptions} and \ref{Kolesar restrictions}, $\tau_{tsls}$ may be written as
\begin{equation} \label{eq:tau_TSLS decomposition}
     \tau_{tsls} = \frac{E[s(X)\omega(x)\tau(x)]}{E[s(X)\omega(x)]},
\end{equation}
with
\begin{align}
    &\omega(x) = \text{Var}(Z|X = x) \; |p(x,1) - p(x,0)|, \label{eq:decomposition notation definition}\\
    &\tau(x) = E[Y(1) - Y(0)|D(1) \neq D(0), X = x]. \notag
\end{align}
For completeness, Appendix \ref{sec:beta derivation} provides a derivation. $\tau(x)$ is the conditional local average treatment effect (LATE) for units with $X = x$. That is, an average of the treatment effects experienced by the switchers in the $X = x$ stratum.  $\omega(x)$ is the proportion of switchers with $X = x$ scaled by the conditional variance of $Z$.  

The decomposition \eqref{eq:tau_TSLS decomposition} is a weighted average of $\tau(x)$ with the weights $s(X)\omega(x) / E[s(X)\omega(x)]$. 
If there are compliers and defiers, then $s(X)$ takes values $-1$ and $1$, and some weights are negative. Negative weights are problematic in two ways. First, even if the sign of $\tau(x)$ is positive for all possible values of $x$, the sign of $\tau_{tsls}$ may be negative, and vice versa.\footnote{In the terminology of \citet{Blandhol_LATE_2026}, the TSLS estimand is not weakly causal.} Second, the denominator of \eqref{eq:tau_TSLS decomposition} can be expressed as $\Pr(s(X) = 1)E[\omega(x)|s(X) = 1] - \Pr(s(X) = -1)E[\omega(x)|s(X) = -1]$. Its magnitude is therefore determined by the difference in weights between the two types of switchers. If both types are present the denominator becomes smaller. In a sense, the instrument becomes weaker.

The root of the problem is misspecification. The specification \eqref{eq:TSLS specification} imposes that $Z$ and $D$ are monotonically related. In doing so, it gets the sign `wrong' for one type of switcher. This problem can be resolved by a simple correction to the estimand \eqref{eq:tsls estimand}. Suppose we replace $Z - L[Z|X]$ with $s(X)(Z - L[Z|X])$. Under Assumptions \ref{assumption:LATE identifying assumptions} and \ref{Kolesar restrictions}, the modified estimand can be written as
\begin{equation} \label{eq:tau sign corrected}
    \tau_r = \frac{E[Ys(X)(Z - E[Z|X = x])]}{E[Ds(X)(Z - E[Z|X = x])]} = \frac{E[\omega(x)\tau(x)]}{E[\omega(x)]},
\end{equation}
with all quantities defined as in \eqref{eq:decomposition notation definition}. For completeness, a derivation is given in Appendix \ref{sec:sign corrected estimator derivation}. The estimand \eqref{eq:tau sign corrected} is guaranteed to be a weighted average with all weights nonnegative. 

This correction has a straightforward interpretation. Defiers for the instrument $Z$ are compliers for the instrument $-Z$. It follows that, by construction, all switchers for the transformed instrument $s(X)(Z - L[Z|X])$ are compliers, and hence negative weights are no longer an issue. 

This reordered IV estimator was originally proposed in \citet{sloczynski2026lineariv}, who suggests two-stage least squares with the instrument
\begin{equation*}
    Z_R = s(X)Z + \frac{1 - s(X)}{2}.
\end{equation*}
In the asymptotic setting, this instrument leads to the moment condition 
\begin{equation}\label{eq:sloczynski reordered IV moment}
    \frac{E[Y(Z_R - L[Z_R|X= x])]}{E[D(Z_R - L[Z_R|X= x])]}.
\end{equation}
The moment condition \eqref{eq:tau sign corrected} can then be obtained by imposing Assumption \ref{Kolesar restrictions}, which here requires that the conditional expectation of the transformed instrument $Z_R$ given $X$ coincides with its linear projection on $X$. 

A complication with this approach is that $E[Z|X=x] = L[Z|X=x]$ does not imply that $E[Z_R|X=x] = L[Z_R|X=x]$. That is, even if rich covariates holds for the original instrument, it may not for the reordered instrument. Suppose that $Z$ and $X$ are independent and that $E[Z] = p_z \neq 1/2$. As long as $X$ includes a constant,  $E[Z|X=x] = L[Z|X=x]$ is immediate. However, 
\begin{equation*}
    E[Z_R|X=x] = s(x)p_z + \frac{1 - s(x)}{2},
\end{equation*}
which is not a linear function of $X$. Hence, $E[Z_R|X=x] \neq L[Z_R|X=x]$. Consider instead two-stage least squares in the asymptotic setting with the transformed instrument $s(x)(Z - L[Z|X=x])$. Under Assumption \ref{Kolesar restrictions},
\begin{equation*}
    % E[s(X)(Z - L[Z|X])|X=x] = s(x)(E[Z|X=x] - L[Z|X=x]) = s(x)(E[Z|X=x] - E[Z|X=x]) = 0,
    E[s(X)(Z - L[Z|X])|X=x] = s(x)(E[Z|X=x] - L[Z|X=x])  = 0,
\end{equation*}
and hence $E[s(X)(Z - L[Z|X)|X=x] = L[s(X)(Z - L[Z|X])|X=x]$. It is then straightforward to derive \eqref{eq:tau sign corrected}. Notice that it is necessary to orthogonalise the instrument before reordering. If $Z$ satisfies Assumption \ref{Kolesar restrictions}, it does not follow that conditional expectation of $s(X)Z$ coincides with its linear projection on $X$. 

\subsection{The Asymptotic Distribution of Reordered IV}\label{sec:reordered IV asymptotic dist}

The discussion above assumes that $s(X)$ is known, whereas in general it must be estimated from the data. Equation \eqref{eq:propensity score difference} implies that
\begin{equation*}
    s(X) = 2\mathbbm{1}\{p(X,1) - p(X,0) \geq 0\} - 1.
\end{equation*}
Given an estimated propensity score function $\hat{p}(X,Z)$, we can define an estimated sign function $\hat{s}(X)$ as
\begin{equation}\label{eq:sign function estimator}
    \hat{s}(X) = 2 \mathbbm{1}\{\hat{p}(X,1) - \hat{p}(X,0) \geq 0\} - 1.
\end{equation}
A feasible reordered IV estimator based on the sample analog of the moment condition \eqref{eq:tau sign corrected} is then
\begin{equation}\label{eq:reordered moment condition}
    \hat{\tau}_f = \frac{\sum_{i = 1}^n \hat{s}(X_i)Y_i(Z_i - X_i^T\hat{\gamma}) / n}{\sum_{i = 1}^n \hat{s}(X_i)D_i(Z_i - X_i^T\hat{\gamma}) /n },  
\end{equation}
where $X^T\hat{\gamma}$ is the sample linear projection of $Z$ on $X$. Under Assumption \ref{Kolesar restrictions} this is a consistent estimator for $E[Z|X = x]$. To understand the asymptotics of the feasible estimator \eqref{eq:reordered moment condition}, it is helpful to define the following oracle estimator
\begin{equation}\label{eq:oracle moment condition}
    \hat{\tau}_o = \frac{\sum_{i = 1}^n s(X_i)Y_i(Z_i - X_i^T\hat{\gamma}) / n}{\sum_{i = 1}^n s(X_i)D_i(Z_i - X_i^T\hat{\gamma}) /n }.
\end{equation}
This oracle is still subject to finite sample noise and must estimate $\gamma$, but has full knowledge of $s(X)$. 

The following assumptions place restrictions on the behaviour of the estimator $\hat{p}(x,z)$ and the distribution of $p(X,1) - p(X,0)$. Some additional regularity conditions are stated in Assumption \ref{assumption:estimator regularity conditions} in Appendix \ref{appendix:generic propensity score estimator proofs}.
\begin{assumption}[$\sqrt{n}$-Uniform  Consistency]\label{assumption:propensity score uniform convergence} 
Let $||\hat{p} - p||_{\infty} = \sup_{x \in \mathcal{X}, z \in \{0,1\}} |\hat{p}(x,z) - p(x,z)|$,
\begin{equation*}
    ||\hat{p} - p||_{\infty}  = O_p(n^{-1/2})
\end{equation*}
\end{assumption}

\begin{assumption}[VC-Class]\label{assumption:VC class}
 Define the class of functions 
 \begin{equation*}
  \mathcal{S} \coloneqq \{s(X) = 2\mathbbm{1}\{p(X,1) \geq p(X,0)\} - 1:p \in \mathcal{P}\}   
 \end{equation*}
 where $\mathcal{P}$ is the class of propensity score functions. $\mathcal{S}$ is a Vapnik-Chervonenkis (VC) subgraph class of functions. 
\end{assumption}

\begin{assumption}[Margin Condition]\label{assumption:margin condition}
There exist $C > 0$, $\eta > 0$, and $\zeta > 0$ such that for $0 < t \leq \eta$, 
    \begin{equation*}
        \Pr(|p(x,1) - p(x,0)| \leq t) \leq C t^{\zeta}.
    \end{equation*} 
\end{assumption}
Assumption \ref{assumption:propensity score uniform convergence} imposes that the propensity score estimator is uniformly consistent. I impose this form of consistency as it enables results to be derived in a transparent manner. Assumption \ref{assumption:VC class} restricts the complexity of the decision boundary induced by the propensity score functions. It rules out decision boundaries that are arbitrarily flexible. This Assumption is used to deal with several empirical process type terms. Assumptions \ref{assumption:propensity score uniform convergence} and \ref{assumption:VC class}
hold for a variety of functional forms. For example, if covariates have bounded support, they hold for any parameteric single index model, such as probit and logit, where the index function is Lipschitz continuous. This is discussed in more detail in Section \ref{sec:general case}. 
Assumption \ref{assumption:margin condition} rules out distributions of $|p(x,1) - p(x,0)|$ that have mass points at $0$, and densities that grow too rapidly in this neighbourhood. If $|p(x,1) - p(x,0)|$ has a bounded density, then Assumption \ref{assumption:margin condition} holds with $\zeta = 1$. Margin conditions are also used in \citet{kitagawa2018should} and \citet{semenova2025generalized}.

The following theorem establishes the asymptotic distributions of the feasible and oracle estimators
\begin{theorem}\label{theorem:estimator asymptotic normality}
    Suppose Assumptions \ref{assumption:LATE identifying assumptions}, \ref{Kolesar restrictions} and \ref{assumption:estimator regularity conditions} hold, then
      \begin{align*}
        &\sqrt{n}(\hat{\tau}_o - \tau_r) \xrightarrow{d} N(0, \sigma_{\tau_o}) 
        % &\sigma_{\tau_r}^2 = \xi^T\Omega \xi
    \end{align*}
    If, in addition, Assumptions \ref{assumption:propensity score uniform convergence} - \ref{assumption:margin condition} hold, then
    \begin{equation*}
        \sqrt{n}(\hat{\tau}_f - \hat{\tau}_o) = o_p(1)
    \end{equation*}
\end{theorem}
where $\tau_r$ is the asymptotic estimand given in \eqref{eq:tau sign corrected}. A proof is given in Appendix \ref{appendix:generic propensity score estimator proofs}. This theorem states that the oracle estimator is $\sqrt{n}$-consistent and asymptotically normal, and that the feasible estimator converges in probability to the oracle estimator. That is, estimating $s(X)$ does not affect the asymptotic distribution of the estimator. The theorem below provides an estimator for the standard error $\sigma_{\tau_o}$
\begin{theorem}\label{theorem:oracle variance}
    Write $\hat{e}_{Zi} = Z_i - X_i^T\hat{\gamma}$ and $\hat{e}_{Yi} = Y_i - \hat{\tau}_fD_i$. Let
    \begin{equation}\label{eq:standard error estimator}
        \hat{\sigma}_{\tau_o} = \sqrt{\frac{\sum_{i = 1}^n\hat{e}_{Zi}^2(\hat{e}_{Yi}\hat{s}(X_i) - (\sum_{i = 1}^n \hat{e}_{Yi}\hat{s}(X_i)X_i / n)^T(\sum_{i = 1}^n X_iX_i^T / n)^{-1}X_i)^2 / n}{(\sum_{i = 1}^n D_i\hat{s}(X_i)\hat{e}_{Zi} / n)^2}}.
    \end{equation}
    Suppose Assumptions \ref{assumption:LATE identifying assumptions} - \ref{assumption:margin condition}, \ref{assumption:estimator regularity conditions}, and \ref{assumption:variance regularity conditions} hold. Then
    \begin{equation*}
        \hat{\sigma}_{\tau_o} - \sigma_{\tau_o} = o_p(1)
    \end{equation*}
\end{theorem}
These standard errors are similar to those obtained in \citet{white1982instrumental}, with the addition of the estimated function $\hat{s}(X)$. They are robust in the sense that they do not assume homoscedasticity: the variance of the unobservables is not required to be constant over all values of $X$.

The result of Theorem \ref{theorem:estimator asymptotic normality} can be understood as follows. The feasible and oracle estimators differ only in replacing $s(X)$ with the estimate $\hat{s}(X)$. 
In a decomposition, replacing $s(X)$ with $\hat{s}(X)$ leads to additional terms like $E[(\hat{s}(X) - s(X))D(Z - X^T\gamma)]$, which adjust for the plug-in estimate. These  terms are bounded in magnitude by the expectation of $\mathbbm{1}\{\hat{s}(X) \neq s(X)\}$ multiplied by $|p(X,1) - p(X,0)|$. For example,
\begin{align*}
    |E[(\hat{s}(X) - s(X))D(Z - X^T\gamma)]| &=  |E[(\hat{s}(x) - s(x))\text{Var}(Z|X = x)(p(x,1) -p(x,0)]|, \\
      &\leq C E[\mathbbm{1}\{\hat{s}(x) \neq s(x)\} |p(x,1) - p(x,0)|].
\end{align*}
Under Assumption \ref{assumption:propensity score uniform convergence}, $|p(x,1) - p(x,0)|$ is small whenever $\mathbbm{1}\{\hat{s}(X) \neq s(X)\} = 1$. The event $\hat{s}(x) \neq s(x)$ indicates a classification error.  If $\hat{s}(X) = - 1$ and $s(X) = 1$, compliers are misclassified as defiers. If $\hat{s}(X) = 1$ and $s(X) = -1$, defiers are misclassified as compliers. Using the form of the sign function,
\begin{equation*}
     \hat{s}(x) \neq s(x) \implies |p(x,1) - p(x,0)| \leq |\hat{p}(x,1) - \hat{p}(x,0) - (p(x,1) - p(x,0))|. 
\end{equation*}
The decision boundary for $s(x)$ is $p(x,1) - p(x,0) = 0$. $|p(x,1) - p(x,0)|$ measures the distance from this boundary. Instead of $p(x,z)$, $\hat{s}(X)$ uses the estimated propensity score function $\hat{p}(x,z)$ to classify switchers. For misclassification to occur, the distance between $\hat{p}(x,1) - \hat{p}(x,0)$ and $p(x,1) - p(x,0)$, must exceed $|p(x,1) - p(x,0)|$. The sup norm $||\hat{p} - p||_{\infty}$ provides a bound on this distance,
\begin{equation*}
    |\hat{p}(x,1) - \hat{p}(x,0) - (p(x,1) - p(x,0))| \leq 2 ||\hat{p} - p||_{\infty}.
    % \sup_{x \in \mathcal{X}, z \in \{0,1\}} |\hat{p}(x,z) - p(x,z)|
\end{equation*}
Hence,
\begin{align*}
     E[\mathbbm{1}\{\hat{s}(x) \neq s(x)\} |p(x,1) - p(x,0)|] &\leq E[[\mathbbm{1}\{|p(x,1) - p(x,0)| \leq 2||\hat{p} - p||_{\infty}\}|p(x,1) - p(x,0)|], \\
     &\leq  ||\hat{p} - p||_{\infty} \Pr(|p(x,1) - p(x,0)| \leq 2||\hat{p} - p||_{\infty}), \\
     &\leq C ||\hat{p} - p||_{\infty}^{1 + \zeta},
\end{align*}
where the final line uses Assumption \ref{assumption:margin condition}. By Assumption \ref{assumption:propensity score uniform convergence}, $||\hat{p} - p||_{\infty}^{1 + \zeta}$ is $O_p(n^{-(1 + \zeta)/2})$, so $\sqrt{n}||\hat{p} - p||_{\infty}^{1 + \zeta}$ is $o_p(1)$, and these terms vanish asymptotically.  

Intuitively, the correct classification of switchers for $X = x$ does not require that the propensity score function is estimated perfectly, merely that that estimate is within a margin $|p(x,1) - p(x,0)|$. This margin is directly related to the weights in \eqref{eq:reordered moment condition}. Where weights are large, switchers are easy to classify as the margin $|p(x,1) - p(x,0)|$ is large. Asymptotically, classification mistakes occur only where weights are small. This means that their effect on the estimand is negligible.

\subsection{A Simple Example}\label{sec:simple example}

Suppose that covariates consist of a constant and a single categorical variable $X$, and that $Z$ is independent of $X$
\begin{align*}
    &\Pr(Z = 1) = \Pr(Z = 0) = 1 / 2.
\end{align*}
Let $X$ take values $\{-K,...,-1,1,...,K\}$. I assume that $X$ is uniformly distributed: a sample of size $n$ is comprised of $n_x = n / 2K$ observations for each value of $X$. Consider the selection model 
\begin{align*}
    &D = \mathbbm{1}\{\delta_x Z \geq V\},
\end{align*}
with $\delta_x$ chosen so that $p(x,1) - p(x,0) = \kappa x$, where $\kappa > 0$. For $X < 0$, switchers are defiers, for $X > 0$ switchers are compliers, and the mass of switchers increases linearly with the magnitude of $X$. As the propensity score distribution has no mass at $p(x,1) = p(x,0)$, Assumption \ref{assumption:margin condition} holds. Notice that $E[D(Z - E[Z|X])] = 0$, so the standard two-stage least squares estimate does not exist. The outcome process is 
\begin{align*}
    &Y = Y(0) + D(Y(1) - Y(0)), \\
    &Y(0) = U(0), \\ 
    &Y(1) = \beta + U(1),
\end{align*}
where $U(0)$ and $U(1)$ are potential outcome residuals. I assume that $(U(1), U(0), V) \perp \! \! \! \perp (X,Z)$ and $(U(1), U(0), V) \sim N(0, \Sigma)$, where $\Sigma$ is a covariance matrix. For simplicity, the diagonal elements of $\Sigma$ are set to 1. In the case of $V$, this is without loss of generality.  

In this setting, the quantities defined in \eqref{eq:decomposition notation definition} can be explicitly calculated. For $X = x$,
\begin{align*}
    &\omega(x) = \frac{1}{4}\kappa |x|
    &&s(x) = \begin{cases}
        -1 & x < 0 \\
        1 & x > 0
    \end{cases} 
    &&\tau(x) = \beta + (\rho_{1V} -  \rho_{0V})s(X)\frac{\phi(0) - \phi(\delta_x)}{\kappa |x|},
\end{align*}
where $\rho_{1V}$ is the correlation between $U(1)$ and $V$, $\rho_{0V}$ is correlation between $U(0)$ and $V$, and $\phi(\cdot)$ is the standard normal density. Using the decomposition \eqref{eq:tau sign corrected}, the asymptotic reordered IV estimand is
\begin{align*}
    \frac{\sum_{x}\Pr(X = x) \omega(x)\tau(x)}{\sum_{x}\Pr(X = x) \omega(x)} = \beta + \frac{(\rho_{1V} - \rho_{0V})\sum_x s(X)(\phi(0) - \phi(\delta_x))}{\sum_x \kappa |x|} = \beta,
\end{align*}
where the symmetry of the $\delta_x$ results in $\sum_x s(X)(\phi(0) - \phi(\delta_x)) = 0$. 

Given this data generating process, I implement both the feasible and oracle reordered IV estimators. I consider a saturated specification. Estimates of $E[Z|X]$ are obtained by OLS estimation of 
\begin{equation}\label{eq:simple example Z specification}
    Z = \sum_x\mathbbm{1}\{X = x\}g_x + e_Z.
\end{equation}
In this case $\hat{E}[Z|X = x] = \hat{g}_x$, and $\hat{g}_x$ is the sample conditional mean of $Z$ given $X = x$. Notice that Assumption \ref{Kolesar restrictions} is satisfied in this case. The oracle estimate is calculated by \eqref{eq:oracle moment condition} with the estimate $\hat{g}_x$ plugged-in.

Calculation of the feasible estimator also requires $\hat{s}(X)$. Estimates of the propensity score are obtained by OLS estimation of
\begin{equation}\label{eq:simple example D specification}
    D = \sum_{x} \mathbbm{1}\{X = x\}(a_x + d_xZ) + e_D.
\end{equation}
Given this specification, $\hat{p}(x,z) = \hat{a}_x + \hat{d}_x z$, $a_x$ is the sample mean of $D$ conditional on $X = x, Z = 0$, and $d_x$ is the difference between the sample mean of $D$ conditional on $X = x, Z = 1$ and $X = x, Z = 0$. It is easy to show that this estimator satisfies Assumption \ref{assumption:propensity score uniform convergence}. With this functional form, $\hat{s}(x) = \mathbbm{1}\{\hat{d}_x \geq 0\}$.\footnote{If all observations for $X = x$ have the same value of $Z$, $\hat{s}(x)$ is set to 0.} The feasible estimate is calculated by \eqref{eq:reordered moment condition} with $\hat{g}_x$ and $\hat{s}(X)$ plugged in. In addition, estimates of the standard error are calculated by \eqref{eq:standard error estimator}, also with $\hat{g}_x$ and $\hat{s}(X)$ plugged in.

I set $K = 4$, $\kappa = 0.05$. This implies that switcher shares are between $0.05$ and $0.2$. The number of observations for $X = x$ is $n_x = 50$, $100$, $200$, and $400$, with the total sample size given by $8n_x$. The results of Section \ref{sec:reordered IV asymptotic dist} imply that the sampling distribution of the feasible estimator should converge to that of the oracle estimator as misclassification becomes concentrated at covariate values with few switchers. 
Table \ref{tab:misclassification probabilities} shows misclassification probabilities calculated by taking the expectation of $\mathbbm{1}\{\hat{s}(x)\neq s(x)\}$ using the conditional joint distribution of $(D,Z)$. 
% Table \ref{tab:misclassification probabilities} shows misclassification probabilities. Given $X = x$ and $n_x$, each combination of $D$ and $Z$ corresponds to a particular value of $\hat{s}(x)$. These probabilities are calculated by taking the expectation of $\mathbbm{1}\{\hat{s}(x)\neq s(x)\}$ using the conditional joint distribution of $(D,Z)$. 
The first four columns show misclassification probabilities for a given switcher share $\kappa|x|$. The final column is the probability that misclassification occurs for at least one value of $X$. Even with $n_x = 400$, misclassification occurs in a little under $1/3$ of draws. For simplicity, $\beta$ is set to $0$, so the asymptotic reordered IV estimand is zero. The off-diagonal elements of $\Sigma$ are $\rho_{1V} = -0.5$, $\rho_{0V} = 0.5$ and $\rho_{01} = -0.25$ (the correlation between $U_0$ and $U_1$). The value of $\Sigma$ is irrelevant asymptotically, but may matter in finite samples. These correlations imply a positive selection effect: those who opt for treatment will have, on average, more positive treatment effects. 

%%%%%%%%%%%%%%%%%%%%% Probabilities Table %%%%%%%%%%%%%%%%%%%%

\begin{table}
\centering
 \begin{tabular}{c c c c c c}
    \hline \hline
   & $\kappa |x| = 0.05$ & $\kappa |x| = 0.1$ & $\kappa |x| = 0.15$ & $\kappa |x| = 0.2$ & Overall \\ 
  \hline
$n_x = 50$ & 0.363 & 0.240 & 0.143 & 0.074 & 0.853 \\ 
  $n_x = 100$ & 0.309 & 0.158 & 0.064 & 0.020 & 0.715 \\ 
  $n_x = 200$ & 0.240 & 0.078 & 0.016 & 0.002 & 0.525 \\ 
  $n_x = 400$ & 0.158 & 0.022 & 0.001 & 0.000 & 0.324 \\ 
  \hline
    \end{tabular}
    \caption{Probability of misclassification given $n_x$.}
    \label{tab:misclassification probabilities}
\end{table}

\begin{figure}
    \centering
     \begin{subfigure}[b]{0.45 \textwidth}
    \centering
          \includegraphics[trim = 0 0 0 0, width = \linewidth, keepaspectratio]{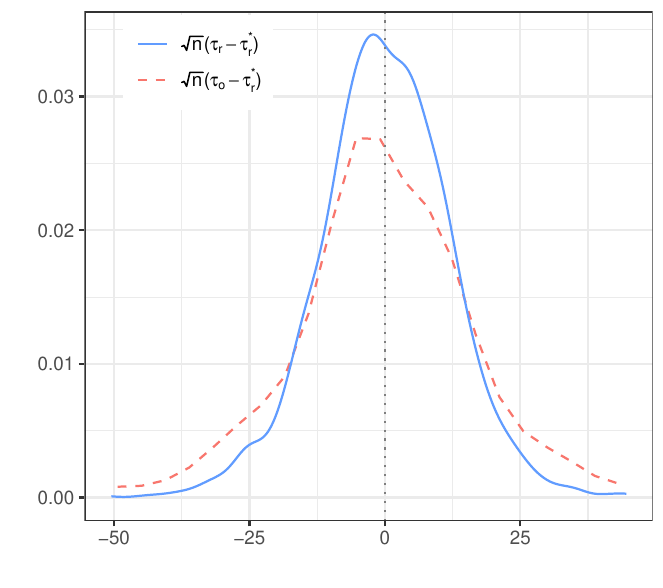}
    \caption{$n_x = 50, n = 400$}\label{fig:50 panel}
    \end{subfigure}   
      \begin{subfigure}[b]{0.45 \textwidth}
    \centering
          \includegraphics[trim = 0 0 0 0, width = \linewidth, keepaspectratio]{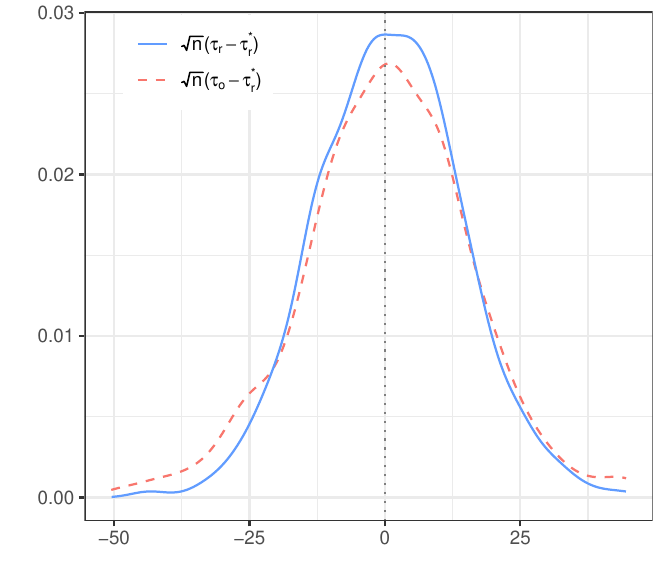}
    \caption{$n_x = 100, n = 800$}\label{fig:100 panel}
    \end{subfigure}\\
    
      \begin{subfigure}[b]{0.45 \textwidth}
    \centering
          \includegraphics[trim = 0 0 0 0, width = \linewidth, keepaspectratio]{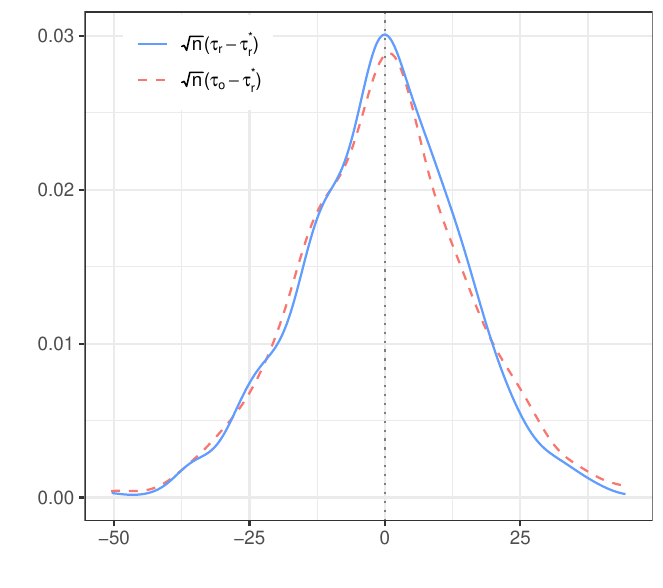}
    \caption{$n_x = 200, n = 1600$}\label{fig:200 panel}
    \end{subfigure}
    \begin{subfigure}[b]{0.45 \textwidth}
    \centering
          \includegraphics[trim = 0 0 0 0, width = \linewidth, keepaspectratio]{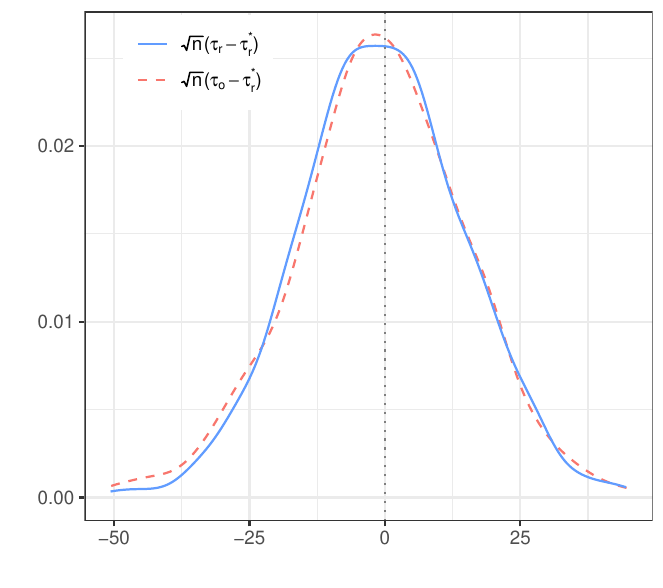}
    \caption{$n_x = 400, n = 3200$}\label{fig:400 panel}
    \end{subfigure}\\
    \caption{Densities of $\sqrt{n}(\hat{\tau}_{f} - \tau_r)$ and $\sqrt{n}(\hat{\tau}_o - \tau_r)$. $n$ is the sample size, $n_x$ is the number of observations for each value of $X$.  Densities are calculated using results from 1,000 draws and the rule-of-thumb bandwidth.}\label{fig:oracle and feasible densities}
\end{figure}

Table \ref{tab:sampling distribution summary statistics} contains summary statistics for $\hat{\tau}_f$ and $\hat{\tau}_o$ calculated from 1,000 draws for each sample size. Figure \ref{fig:oracle and feasible densities} plots the densities of $\sqrt{n}(\hat{\tau}_f - \tau_r)$ and $\sqrt{n}(\hat{\tau}_0 - \tau_r)$. The sampling distributions behave in line with the results of Section \ref{sec:reordered IV asymptotic dist}. For $n_x = 50$, the two are dissimilar, but converge as the sample size increases. The sampling distribution of the oracle estimator is more dispersed than that of the feasible estimator, particularly in the smaller sample sizes. This arises due to negative weights. The oracle estimand is a weighted sum with nonnegative weights when the data is distributed according to the population distribution. The feasible estimator used here is, by construction, a weighted sum with nonngeative weights for any sample.\footnote{The estimated sign function specified here can be written as
\begin{equation*}
    \hat{s}(x) = \text{sign}\left(\frac{\sum_i \mathbbm{1}\{X_i = x\}Z_iD_i}{\sum_i \mathbbm{1}\{X_i = x\}Z_i} -  \frac{\sum_i \mathbbm{1}\{X_i = x\}(1 - Z_i)D_i}{\sum_i \mathbbm{1}\{X_i = x\}(1 - Z_i)}\right).
\end{equation*}
Let $\bar{Z}(x) = \sum_{i}\mathbbm{1}\{X_i = x\}Z_i/\sum_i \mathbbm{1}\{X_i = x\}$. Given that $E[Z|X]$ is estimated by $\bar{Z}(x)$,  the denominator of the oracle reordered IV estimator is
% \begin{align*}
%     \frac{\sum_x s(X) \mathbbm{1}\{X_i = x\}D_i(Z_i - \bar{Z}(x))}{n} = \frac{n_x}{n}\sum_x s(X) \bar{Z}(x)\left(1 - \bar{Z}(x) \right)\left(\frac{\sum_i \mathbbm{1}\{X_i = x\}Z_iD_i}{\sum_i \mathbbm{1}\{X_i = x\}Z_i} -  \frac{\sum_i \mathbbm{1}\{X_i = x\}(1 - Z_i)D_i}{\sum_i \mathbbm{1}\{X_i = x\}(1 - Z_i)}\right)
% \end{align*}
\begin{equation*}
     \frac{n_x}{n}\sum_x s(X) \bar{Z}(x)\left(1 - \bar{Z}(x) \right)\left(\frac{\sum_i \mathbbm{1}\{X_i = x\}Z_iD_i}{\sum_i \mathbbm{1}\{X_i = x\}Z_i} -  \frac{\sum_i \mathbbm{1}\{X_i = x\}(1 - Z_i)D_i}{\sum_i \mathbbm{1}\{X_i = x\}(1 - Z_i)}\right).
\end{equation*}
If $s(X)$ coincides with $\hat{s}(x)$, then the denominator is a sum of nonnegative terms. If $s(X) \neq \hat{s}(x)$ for some $x$, then the denominator includes negative terms.} When $s(X) \neq \hat{s}(X)$, the oracle estimator includes negative weights. This decreases the magnitude of the denominator, which increases the variance of the estimator. In terms of mean squared error (MSE), the feasible estimator is preferable to the oracle estimator, but the oracle estimator generally exhibits slightly less bias. Table \ref{tab:simple example coverage rates} presents coverage rates for confidence intervals calculated using the estimated standard error defined in \eqref{eq:standard error estimator} and the feasible and oracle estimates. For smaller sample sizes, the confidence intervals exhibit slight under coverage for the oracle estimates and slight over coverage for the feasible estimates, but both dimish as the sample size increases. This is consistent with the results in Table \ref{tab:sampling distribution summary statistics}. The finite sample oracle estimator is noisier than its asymptotic counterpart, whereas the feasible estimator is more stable than its asymptotic counterpart. As a consequence, the asymptotic standard error is too small for the oracle estimator and too large for the feasible estimator.   

Given the results of Section \ref{sec:general case}, we would expect the feasible reordered IV estimator should converge to the oracle estimator, as is the case here. However, the specific form this convergence takes here, the feasible estimator being more stable than the oracle estimator, is a function of the saturated specification. In particular, it rests on $\hat{s}(X)$ being equal to the sign of the sample conditional covariance for each $X$, which is not an implication of Assumption \ref{assumption:propensity score uniform convergence} and does not hold for a generic propensity score estimator.  

%%%%%%%%%%%%%%%%% Summary Statistics Table %%%%%%%%%%%%%%%%%

\begin{table}
\centering
 \begin{tabular}{c c c c c c c}
    \hline \hline
    $n_x$  & Mean & Standard Error & MSE & Median & First Quartile  & Third Quartile  \\
    \hline
    \addlinespace[0.1cm]
      \multicolumn{7}{l}{\textbf{Oracle Estimator}} \\
50 & -0.030 & 3.305 & 10.924 & -0.048 & -0.473 & 0.492 \\ 
  100 & 0.001 & 0.584 & 0.341 & 0.021 & -0.324 & 0.360 \\ 
  200 & -0.012 & 0.399 & 0.159 & -0.002 & -0.270 & 0.238 \\ 
  400 & -0.016 & 0.281 & 0.079 & -0.015 & -0.192 & 0.170 \\ 

  \addlinespace[0.1cm]

    \multicolumn{7}{l}{\textbf{Feasible Estimator}} \\
50 & 0.009 & 0.620 & 0.384 & -0.020 & -0.365 & 0.389 \\ 
  100 & 0.029 & 0.478 & 0.230 & 0.029 & -0.288 & 0.335 \\ 
  200 & -0.013 & 0.373 & 0.140 & -0.002 & -0.251 & 0.229 \\ 
  400 & -0.009 & 0.267 & 0.072 & -0.014 & -0.185 & 0.162 \\ 

  \hline
    \end{tabular}
    \caption{Summary statistics for the sampling distribution of the oracle and feasible estimators. Results are for 1,000 draws.}
    \label{tab:sampling distribution summary statistics}
\end{table}

%%%%%%%%%%%%%%%%%%%%% Densities Figure %%%%%%%%%%%%%%%%%%%%

%%%%%%%%%%%%%%%%% Coverage Rates Table %%%%%%%%%%%%%%%%%

\begin{table}
\centering
 \begin{tabular}{c c c c c c c}
    \hline \hline
    & \multicolumn{3}{c}{$\hat{\tau}_f$} & \multicolumn{3}{c}{$\hat{\tau}_o$} \\
  $n_x$  & 90\% & 95\% & 99\% & 90\% & 95\% & 99\% \\ 
  \hline
 50 & 0.962 & 0.992 & 0.999 & 0.801 & 0.859 & 0.904 \\ 
  100 & 0.933 & 0.981 & 0.998 & 0.870 & 0.933 & 0.970 \\ 
  200 & 0.913 & 0.967 & 0.988 & 0.882 & 0.946 & 0.978 \\ 
  400 & 0.899 & 0.955 & 0.989 & 0.881 & 0.939 & 0.976 \\ 
  \hline
    \end{tabular}
    \caption{Coverage rates of the $90\%$, $95\%$ and $99\%$ confidence intervals. Results are for 1,000 draws.}
    \label{tab:simple example coverage rates}
\end{table}

\section{Semiparametric Reordered IV}\label{sec:general case}

The example in Section \ref{sec:simple example} uses a saturated specification with $s(X)$ estimated as the difference in sample conditional means. This specification is only feasible when there are no continuous covariates, and the number of covariate strata is small relative to the sample size. In this section, I develop a general reordered IV estimator which is not subject to these limitations. 

\subsection{Propensity Score Functional Form}

To construct a general estimator, I assume a semiparametric functional form for the propensity score function.
\begin{assumption}[Functional Form]\label{assumption: propensity score functional form}
The propensity score may be written as
\begin{equation*}
    p(X,Z) = \varphi(X^T\alpha + ZX^T\delta)
\end{equation*}
where $\varphi(\cdot):\mathbb{R} \rightarrow[0,1]$ is an unknown strictly increasing function, and $\alpha \in \mathcal{A} \subset \mathbb{R}^{d_x}$ and $\delta \in \mathcal{D}\subset \mathbb{R}^{d_x}$ are vectors of parameters.
\end{assumption}

Assumption \ref{assumption: propensity score functional form} states that the propensity score function is a single index model with an unknown monotonic link function $\varphi(\cdot)$. This functional form accommodates all parametric single index models, such as probit and logit, but is more flexible as the link function is left unspecified. 

Assumption \ref{assumption: propensity score functional form} leads to a simple form for $s(X)$. Recall that $s(X) = 2\mathbbm{1}\{p(x,1) \geq p(x,0)\} -  1$. Imposing $p(x,z) = \varphi(x^T\alpha + zx^T\delta)$ and using that $\varphi(\cdot)$ is strictly increasing, 
\begin{equation} \label{eq:semiparametric decision boundary}
    p(x,1) \geq p(x,0) \iff x^T\delta \geq 0.
\end{equation}
It follows that, to construct an estimate of $s(X)$, we require only estimates of the interaction parameters $\delta$. The function $\varphi(\cdot)$ is irrelevant. This is advantageous as, in semiparametric models, the parametric component is typically estimated at a faster rate than the nonparametric component. 

Section \ref{sec:reordered IV asymptotic dist} showed asymptotic normality and oracle equivalence of the feasible reordered IV estimator provided that propensity score estimates satisfy uniform consistency (Assumption \ref{assumption:propensity score uniform convergence}) and $s(X)$ belongs to a VC subgraph class of functions (Assumption \ref{assumption:VC class}). As $x^T\delta$ is a finite dimensional vector space, it is straightforward to show that $s(X) = \mathbbm{1}\{x^T\delta \geq 0\}$ belongs to a VC subgraph class. Thus, Assumption \ref{assumption: propensity score functional form} implies Assumption \ref{assumption:VC class}. However, Assumption \ref{assumption:propensity score uniform convergence} does not follow from Assumption \ref{assumption: propensity score functional form}. I replace it with Assumption \ref{assumption: not uniform convergence}, which plays the same role. Let $\hat{\delta}$ be an estimator for $\delta$. 
\begin{assumption}\label{assumption: not uniform convergence} 
$\left.\right.$
\begin{enumerate}[(i)]
    \item $\hat{\delta} - \delta = O_p(n^{-1/2})$
    \item There exists a universal constant $C > 0$ such that, for any $x \in \mathcal{X}$, 
    \begin{equation*}
        |p(x,1) - p(x,0)| \leq C |x^T\delta|
    \end{equation*}
    \item $E[|\tau(X)|\cdot||X||] < \infty$
\end{enumerate}
\end{assumption}

Assumption \ref{assumption:propensity score uniform convergence} was used to bound (in probability) terms such as $\Pr(\hat{s}(X) \neq s(X))$. Assumption \ref{assumption: not uniform convergence} fulfills the same role. Given Assumption \ref{assumption: propensity score functional form}, for fixed $X = x$
\begin{equation*}
    \hat{s}(x) \neq s(X) \implies |x^T\delta| \leq |x^T(\delta - \hat{\delta})| \leq ||x||\cdot||\delta - \hat{\delta}||
\end{equation*}
Combining with Assumption \ref{assumption: not uniform convergence} (ii), if $\hat{s}(x) \neq s(x)$
\begin{equation*}
    |p(x,1) - p(x,0)| \leq Cx^T\delta \leq C ||x||\cdot||\delta - \hat{\delta}||
\end{equation*}
so that
\begin{equation*}
    \Pr(\hat{s}(x) \neq s(x)) \leq \Pr(|p(x,1) - p(x,0)| \leq C||x||\cdot||\delta - \hat{\delta}||)
\end{equation*}
Assumption \ref{assumption: not uniform convergence} (iii) implies that $||x||$ is bounded with high probability. Assumption \ref{assumption:margin condition}, Assumption \ref{assumption: not uniform convergence} (i), and a union bound argument imply that $\Pr(\hat{s}(x) \neq s(x)) = o_p(1)$. 

\subsection{Estimation of $s(X)$}\label{sec:MRC estimator description}

As knowledge of $\varphi(\cdot)$ is not required, I use an estimator which avoids explicitly estimating it: the Maximum Rank Correlation (MRC) estimator of \citet{han1987non}. 

To introduce this estimator, let $X = (1,X_{1})$ where $X_1$ contains all non-constant conditioning covariates apart from the constant. Write $\alpha = (\alpha_0, \alpha_1)$ and $\delta = (\delta_0, \delta_{1})$ so that $X^T\alpha = \alpha_0 + X_1^T\alpha_1$ and $ZX^T\delta = \delta_0 Z + Z(X^T\delta_1)$. Define the normalised parameter vector 
\begin{equation*}
    (\tilde{\alpha}_1, \tilde{\delta}_0, \tilde{\delta}_1) \coloneqq \frac{(\alpha_1,\delta_0,\delta_1)}{||(\alpha_1,\delta_0,\delta_1)||},
\end{equation*}
and say $(\tilde{\alpha}_1, \tilde{\delta}_0, \tilde{\delta}_1) \in \tilde{\mathcal{A}}_1 \times \tilde{\mathcal{D}}_0 \times \tilde{\mathcal{D}}_1$.
Let $n_1$ be the number of observations with $D = 1$, and $n_0$ the number with $D = 0$. The MRC estimator is
\begin{equation}\label{eq:MRC criterion binary outcome}
    (\hat{\tilde{\alpha}}_1, \hat{\tilde{\delta}}_0, \hat{\tilde{\delta}}_1) = 
    \underset{(\tilde{\alpha}_1, \tilde{\delta}_0, \tilde{\delta}_1) \in \tilde{\mathcal{A}}_1 \times \tilde{\mathcal{D}}_0 \times \tilde{\mathcal{D}}_1}{\text{argmax}} {N\choose2}^{-1}\sum_{i = 1}^{n_1}\sum_{j =1}^{n_0}
    \mathbbm{1}\{X_{1i}^T\tilde{\alpha}_1 + Z_i \tilde{\delta}_0+ Z_i X_{1i}^T\tilde{\delta}_1 > X_{1j}^T\tilde{\alpha}_1 + Z_j \tilde{\delta}_0 + Z_j X_{1j}^T\tilde{\delta}_1\} .
\end{equation}
This criterion sums over all pairs of observations $i,j$ such $D_i = 1$ and $D_j = 0$. A pair contributes $1$ to the criterion if $X_{1i}^T\tilde{\alpha}_1 + Z_i \tilde{\delta}_0+ Z_i X_{1i}^T\tilde{\delta}_1 > X_{1j}^T\tilde{\alpha}_1 + Z_j \tilde{\delta}_0 + Z_j X_{1j}^T\tilde{\delta}_1$, and 0 otherwise. The total contribution of any observation $i$ with $D_i = 1$ is equal to its rank among all $n_0$ observations with $D_j = 0$. $(\hat{\tilde{\alpha}}_1,\hat{\tilde{\delta}}_0, \hat{\tilde{\delta}}_1)$ is chosen so that no change in value would increase the average rank of $D_i = 1$ observations among the $D_j = 0$ observations. This estimator does not identify $\alpha_0$ as adding a constant to the index does not change ranks. Similarly, multiplying all parameters by a positive constant does not change ranks, so parameters are only identified up to scale. To construct $\hat{s}(x)$, we require only the sign of $x^T\delta$, which is unchanged if we multiply $\delta$ by a positive constant. Hence, estimating $\tilde{\delta} = (\tilde{\delta}_0, \tilde{\delta}_1)$ is sufficient. 

\citet{han1987non} proves that the MRC estimates of $(\tilde{\alpha}_1,\tilde{\delta}_0, \tilde{\delta}_1)$ are consistent, and \citet{sherman1993limiting} that they are $\sqrt{n}$-consistent and asymptotically normal. \citet{subbotin2007asymptotic} shows that standard errors can be estimated by the standard nonparametric bootstrap. The MRC estimator does not explicitly compute the nonparametric function $\varphi(\cdot)$, which simplifies estimation. On the other hand, the criterion function \eqref{eq:MRC criterion binary outcome} is neither smooth nor globally concave. Maximisation must be performed numerically by an algorithm that does not use gradient information, and there may be multiple local maxima. \citet{shin2021exact} show that the maximisation problem can be formulated as a mixed integer programming problem, and the global maximum obtained using a branch and bound algorithm. I use a simplex method with multiple starting points.

\subsection{Estimator Algorithm and Asymptotic Distribution}

The semiparametric feasible reordered IV estimator can be calculated as follows.
\begin{enumerate}
    \item Obtain estimates $
    \hat{\tilde{\delta}}$ using the MRC estimator. Calculate the estimated sign function as
    \begin{equation*}
        \hat{s}(X_i) = 2\mathbbm{1}\{ X_i^T\hat{\tilde{\delta}} \geq 0 \} - 1
    \end{equation*}
    \item Regress $Z$ on $X$ and save the fitted values $X^T\hat{\gamma}$.
    \item Calculate $\hat{\tau}_f$ as
    \begin{equation*}
    \hat{\tau}_f = \frac{\sum_{i = 1}^n Y_i \hat{s}(X_i)(Z_i - X_i^T\hat{\gamma})}{\sum_{i = 1}^n D_i \hat{s}(X_i)(Z_i - X_i^T\hat{\gamma})}.
\end{equation*}
\end{enumerate}

The following Theorem characterises the asymptotic distribution of $\hat{\tau}_f$ with a generic estimator of $\hat{\delta}$. The result is identical to Theorem \ref{theorem:estimator asymptotic normality}, but Assumptions \ref{assumption:propensity score uniform convergence} and \ref{assumption:VC class} are replaced by Assumptions \ref{assumption: propensity score functional form} and \ref{assumption: not uniform convergence}. 

\begin{theorem}\label{theorem:general reordered IV}
    Suppose Assumptions \ref{assumption:LATE identifying assumptions}, \ref{Kolesar restrictions}, \ref{assumption:margin condition} - \ref{assumption: not uniform convergence} and \ref{assumption:estimator regularity conditions} - \ref{assumption:variance regularity conditions} hold. Then
       \begin{equation*}
        \sqrt{n}(\hat{\tau}_f - \hat{\tau}_o) = o_p(1)
    \end{equation*}
    In addition, the estimator \eqref{eq:standard error estimator} remains  consistent for $\sigma_{\tau_o}$.
\end{theorem}

A proof is presented in Appendix \ref{appendix:generic propensity score estimator proofs}. 
Showing that Theorem \ref{theorem:general reordered IV} applies when the MRC estimator is used requires verifying Assumption \ref{assumption: not uniform convergence} (i). \citet{sherman1993limiting} shows asymptotic normality when $X$ contains at least one variable with everywhere positive density (conditional on the other elements of $X$). In the case where $X$ contains only discrete variables, the argument of Section 5 of \citet{Cavanagh1998rank} gives a faster than $\sqrt{n}$ rate of convergence.\footnote{This requires that the link function is strictly increasing, which is assumed in Assumption \ref{assumption: propensity score functional form}.} 
An additional complication is that Assumption \ref{assumption: not uniform convergence} (ii) is stated in terms of $\delta$, while the MRC estimator instead estimates scaled parameters ${\tilde{\delta}}$. However, Assumption \ref{assumption: not uniform convergence} (ii) can be restated for the scaled parameters. 

\section{Simulations}\label{sec:monte carlo}

In this section, I evaluate the finite sample performance of the estimator proposed in Section \ref{sec:general case} through a simulation exercise. Maintaining that $X = (1, X_1)$ with $X_1$ collecting all non-constant covariates, the data generating process is
\begin{align}\label{eq:monte carlo DGP}
    &X_1 \sim N(0, I) \quad\quad Z \sim \text{binomial(1/2)},\\
    &D = \mathbbm{1}\{Z(\delta_0 + X_1^T\delta_1) \geq V\},  \notag \\
    &Y(0) = U(0), \notag\\
    &Y(1) = \beta_0 + X_1^T\beta_1 + U(1), \notag \\
    &Y = D Y(1) + (1 - D)Y(0), \notag \\
    &(V,U(1),U(0)) \sim N(0, \Sigma). \notag
\end{align}
Without loss of generality, the variance of $V$ is normalised to one, but $\Sigma$ is otherwise unrestricted. 

For a particular stratum $(1, x_1)$, the proportion of switchers is $|\Phi(\delta_0 + x_1^T\delta_1) - \Phi(0)|$. The switchers are compliers if $\delta_0 + x_1^T\delta_1 \geq 0$, and defiers otherwise. Integrating over strata, the proportion of compliers in the population is 
\begin{equation}\label{eq:MC total compliers}
    \theta_c = \int_{-\delta_0}^\infty (\Phi(\delta_0 + t) - \Phi(0)) \phi\left(\frac{t}{||\delta_1||}\right) dt 
\end{equation}
where $\Phi(\cdot)$ and $\phi(\cdot)$ denote the standard normal distribution and density. The proportion of defiers is
\begin{equation}\label{eq:MC total defiers}
 \theta_d = \int^{-\delta_0}_{-\infty} (\Phi(0)  - \Phi(\delta_0 + t))\phi\left(\frac{t}{||\delta_1||} \right) dt    
\end{equation}
For any $\delta_1$ such that $||\delta_1|| > 0$, both compliers and defiers exist. Larger values of $||\delta_1||$ increase both the proportions of compliers and defiers. An increase in the value of $\delta_0$ increases the proportion of compliers, and decreases the proportion of defiers. 

For this data generating process, the population estimand can be expressed as
\begin{equation} \label{eq:MC population estimand}
    \tau_r = \beta_0 + \frac{\beta_1^T\delta_1}{||\delta_1||^2}\tau_{x} +
    (E[U(1)V] - E[U(0)V]) \tau_{u}
\end{equation}
with
\begin{align*}
\tau_{x} &= \frac{1}{\theta_c + \theta_d}\left(\int_{-\delta_0}^{\infty} (\Phi(\delta_0 + t) - \Phi(0)) t \phi\left(\frac{t}{||\delta_1||}\right)dt + \int^{-\delta_0}_{-\infty} (\Phi(0) - \Phi(\delta_0 + t)) t \phi\left(\frac{t}{||\delta_1||}\right)dt\right) \\
\tau_{u} &= \frac{1}{\theta_c + \theta_d}\left(\int_{-\delta_0}^{\infty} (\phi(0) - \phi(\delta_0 + t)) \phi\left(\frac{t}{||\delta_1||}\right)dt + \int^{-\delta_0}_{-\infty} (\phi(\delta_0 + t) - \phi(0)) \phi\left(\frac{t}{||\delta_1||}\right)dt\right)
\end{align*}
$\tau_{r}$ can thus be expressed as the sum of the average treatment effect ($\beta_0$) and two additional terms. The first reflects heterogeneity in treatment effects due to the observable controls $X$, the second reflects heterogeneity in treatment effects due to the unobservables $(U(1),U(0),V)$. 

I fix the shares of compliers and defiers, and the population estimand. Equations \eqref{eq:MC total compliers}, \eqref{eq:MC total defiers}, and \eqref{eq:MC population estimand} imply that are determined by $\delta_0$, $||\delta_1||$, $\beta_0$, $\beta_1^T\delta_1$, and $E[U(1)V] - E[U(0)V]$. Hence, I back out values for these parameters, and choose other parameters arbitrarily.

For simplicity, I set $\beta_0 = 0$. For the remaining parameters, I consider two designs. Targets in both cases are given in Table \ref{tab:calibration targets}. The first is a case where weak monotonicity holds. Here, the population share of compliers is $0.11$, and the share of defiers is $0.09$. The second is a case with only compliers, so strong monotonicity holds, but the instrument is weaker. The share of compliers is $0.10$, and the share of defiers is 0. In both cases, parameters are chosen so that $\tau_r$ is $-0.10$. Further details of the parameterisation are presented in Appendix \ref{sec:monte carlo calibration details}.  

\begin{table}
    \centering
    \begin{tabular}{c c c}
    \hline \hline
         &  Design 1 & Design 2\\
    \hline
    $\theta_c$  & 0.11 & 0.10 \\
    $\theta_d$  & 0.09 & 0\\
    $\frac{\beta_1^T\delta_1}{||\delta_1||^2}\tau_{x}$ & -0.05 & 0\\
    $(E[U(1)V] - E[U(0)V])\tau_u$ & -0.05 & -0.10 \\
    \hline
    \end{tabular}
    \caption{Targets}
    \label{tab:calibration targets}
\end{table}

As in Section \ref{sec:simple example}, both the oracle reordered IV estimate and a feasible reordered IV estimate are calculated. Here, the semiparametric estimator of Section \ref{sec:general case} is used rather than the saturated specification of Section \ref{sec:simple example}. In both cases, $E[Z|X]$ is estimated as the sample mean of $X$. As the support $X_1$ is unbounded and $Z$ is binary, $E[Z|X]$ cannot be a linear function of any element of $X_1$. Given this estimate, the oracle estimator is calculated according to \eqref{eq:oracle moment condition}. For the feasible estimator, the propensity score is specified as
\begin{equation*}
    \varphi(\alpha_0 + X_1^T\alpha_1 + Z(\delta_0 + X_1^T\delta_1)). 
\end{equation*}
and $\hat{s}(s)$ is calculated as $2 \mathbbm{1}\{\delta_0 + X_1^T\delta_1 \geq 0\} -1$. For the data generating process considered here, the propensity score is correctly specified, and $\varphi(\cdot)$ is the standard normal cumulative distribution function. As described in Section \ref{sec:MRC estimator description}, the scaled parameter vector $(\tilde{\alpha}_1, \tilde{\delta}_0, \tilde{\delta}_1)$ is estimated by maximising \eqref{eq:MRC criterion binary outcome}. The maximum is obtained by the Nelder-Mead algorithm with multiple starting points. These starting points are thes scaled probit, logit, and linear probability model estimates of $(\alpha_1, \delta_0,\delta_1)$, five random perturbation of each of these estimates, and twenty randomly drawn points. With $\hat{s}(X)$ and the estimate of $E[Z|X]$ in hand, the feasible estimator is calculated using the moment condition \eqref{eq:reordered moment condition}.

\begin{figure}
    \centering
     \begin{subfigure}[b]{0.45 \textwidth}
    \centering
          \includegraphics[trim = 0 0 0 0, width = \linewidth, keepaspectratio]{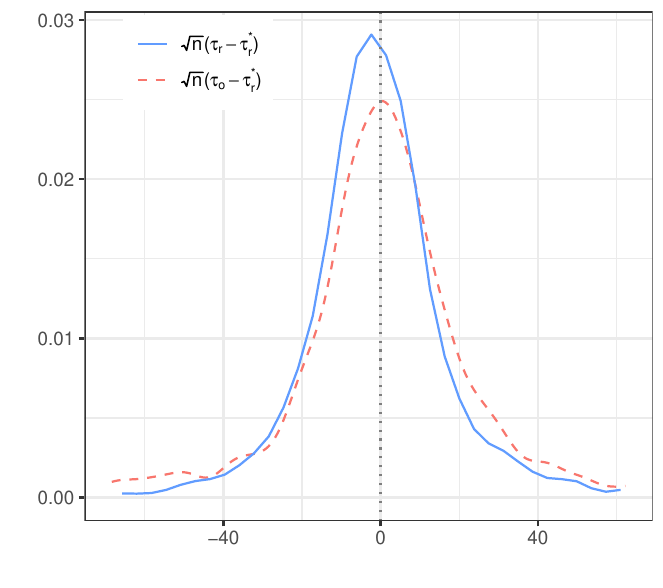}
    \caption{$n = 100$}\label{fig:MC switchers 100 panel}
    \end{subfigure}   
      \begin{subfigure}[b]{0.45 \textwidth}
    \centering
          \includegraphics[trim = 0 0 0 0, width = \linewidth, keepaspectratio]{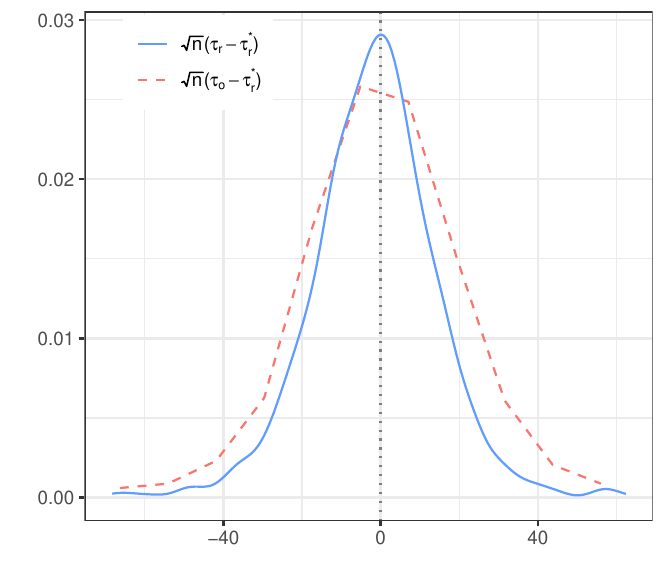}
    \caption{$n = 500$}\label{fig:MC switchers 500 panel}
    \end{subfigure}\\
    
      \begin{subfigure}[b]{0.45 \textwidth}
    \centering
          \includegraphics[trim = 0 0 0 0, width = \linewidth, keepaspectratio]{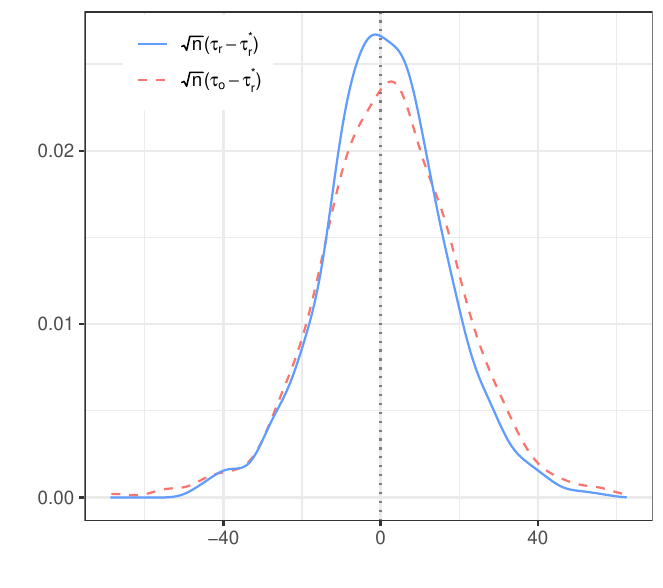}
    \caption{$n = 1000$}\label{fig:MC switchers 1000 panel}
    \end{subfigure}
    \begin{subfigure}[b]{0.45 \textwidth}
    \centering
          \includegraphics[trim = 0 0 0 0, width = \linewidth, keepaspectratio]{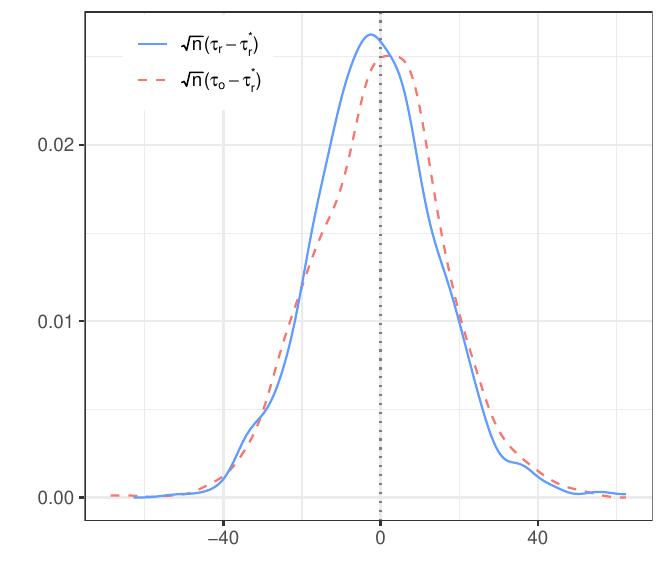}
    \caption{$n = 2000$}\label{fig:MC switchers 2000 panel}
    \end{subfigure}\\
    \caption{Design 1. Densities of $\sqrt{n}(\hat{\tau}_{f} - \tau_r)$ and $\sqrt{n}(\hat{\tau}_o - \tau_r)$. $n$ is the sample size.  Densities are calculated using results from 1,000 draws and the rule-of-thumb bandwidth.}\label{fig:MC switchers oracle and feasible densities}
\end{figure}

\begin{figure}
    \centering
     \begin{subfigure}[b]{0.45 \textwidth}
    \centering
          \includegraphics[trim = 0 0 0 0, width = \linewidth, keepaspectratio]{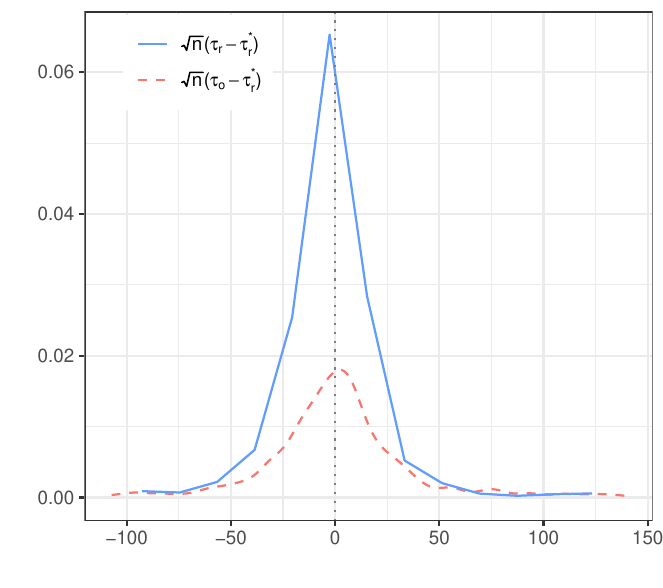}
    \caption{$n = 100$}\label{fig: MC no defiers 100 panel}
    \end{subfigure}   
      \begin{subfigure}[b]{0.45 \textwidth}
    \centering
          \includegraphics[trim = 0 0 0 0, width = \linewidth, keepaspectratio]{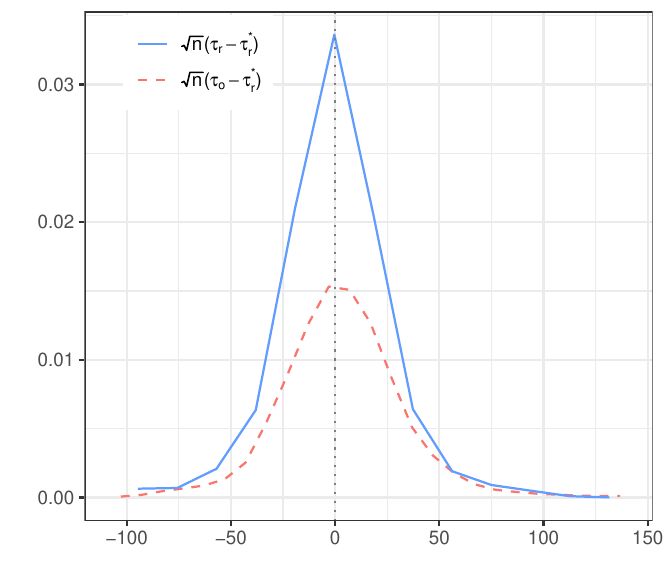}
    \caption{$n = 500$}\label{fig: MC no defiers 500 panel}
    \end{subfigure}\\
    
      \begin{subfigure}[b]{0.45 \textwidth}
    \centering
          \includegraphics[trim = 0 0 0 0, width = \linewidth, keepaspectratio]{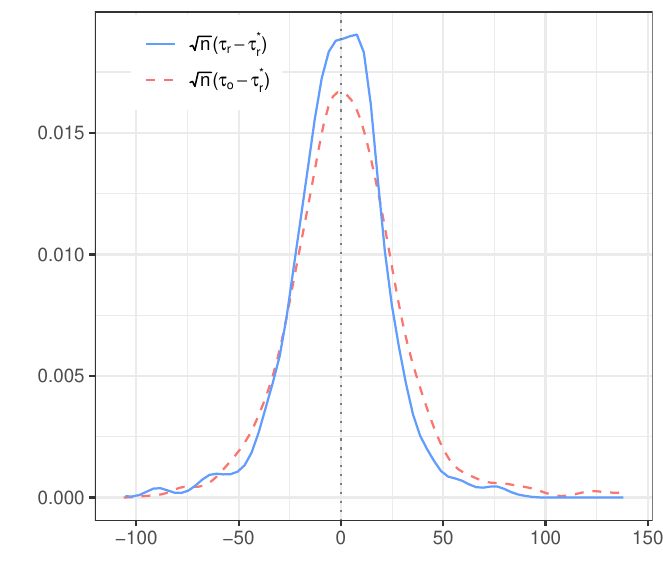}
    \caption{$n = 1000$}\label{fig: MC no defiers 1000 panel}
    \end{subfigure}
    \begin{subfigure}[b]{0.45 \textwidth}
    \centering
          \includegraphics[trim = 0 0 0 0, width = \linewidth, keepaspectratio]{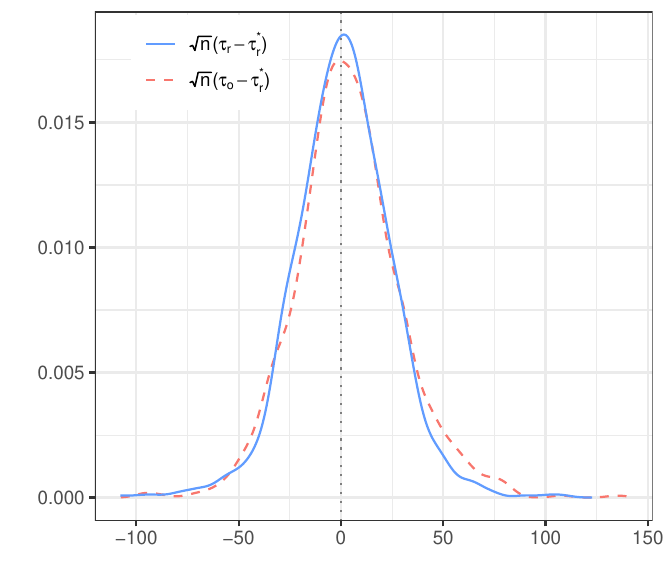}
    \caption{$n = 2000$}\label{fig: MC no defiers 2000 panel}
    \end{subfigure}\\
    \caption{Design 2. Densities of $\sqrt{n}(\hat{\tau}_{f} - \tau_r)$ and $\sqrt{n}(\hat{\tau}_o - \tau_r)$. $n$ is the sample size.  Densities are calculated using results from 1,000 draws and the rule-of-thumb bandwidth.}\label{fig:MC no defiers oracle and feasible densities}
\end{figure}

I consider sample sizes $n = 100, 500, 1000$ and $2000$. For each sample size, $1000$ draws are taken from each data generating process. For the design with both compliers and defiers, Table \ref{tab:MC switchers summary statistics} presents summary statistics for the sampling distribution, Table \ref{tab:MC switchers coverage rates} presents coverage rates for the standard errors, and Figure \ref{fig:MC switchers oracle and feasible densities} plots densities. Results are similar to those for the saturated specification of Section \ref{sec:simple example}. The sampling distribution of the oracle estimator is more dispersed than that of the feasible estimator, but the two converge as the sample size increases. The MSE of the feasible estimator is lower than the oracle estimator, although the feasible estimator can be more biased. Results for the second design, where strong monotonicity holds, are presented in Tables \ref{tab:MC no defiers summary statistics} and \ref{tab:MC no defiers coverage rates} and Figure \ref{fig:MC no defiers oracle and feasible densities}. These results are similar, although the performance of the feasible estimator is slightly worse for the smaller sample sizes. However, as the sample size increases, there is little penalty for using the feasible estimator.

%%%%%%%%%%%%%%%% Design 1 Summary Statistics %%%%%%%%%%%%%%%%%

\begin{table}
\centering
 \begin{tabular}{c c c c c c c}
    \hline \hline
    $n_x$  & Mean & Standard Error & MSE & Median & First Quartile  & Third Quartile  \\
    \hline
    \addlinespace[0.1cm]
      \multicolumn{7}{l}{\textbf{Oracle Estimator}} \\
100 & $<$ -1,000,000 & $>$ 1,000,000 & $>$ 1,000,000 & -0.038 & -1.098 & 1.192 \\ 
  500 & -0.422 & 8.795 & 77.452 & -0.111 & -0.620 & 0.423 \\ 
  1000 & -0.036 & 0.578 & 0.338 & -0.025 & -0.381 & 0.331 \\ 
  2000 & -0.100 & 0.375 & 0.141 & -0.092 & -0.346 & 0.126 \\ 

  \addlinespace[0.1cm]

    \multicolumn{7}{l}{\textbf{Feasible Estimator}} \\
100 & -0.746 & 8.006 & 64.517 & -0.267 & -1.147 & 0.641 \\ 
  500 & -0.193 & 0.876 & 0.775 & -0.154 & -0.590 & 0.240 \\ 
  1000 & -0.070 & 0.500 & 0.251 & -0.080 & -0.372 & 0.240 \\ 
  2000 & -0.127 & 0.353 & 0.126 & -0.135 & -0.353 & 0.086 \\ 

  \hline
    \end{tabular}
    \caption{Design 1. Summary statistics for the sampling distribution of the oracle and feasible estimators. Results are for 1,000 draws.}
    \label{tab:MC switchers summary statistics}
\end{table}

%%%%%%%%%%%%%%%%%%%%% Densities Figure %%%%%%%%%%%%%%%%%%%%

%%%%%%%%%%%%%%%%% Coverage Rates Table %%%%%%%%%%%%%%%%%

\begin{table}
\centering
 \begin{tabular}{c c c c c c c}
    \hline \hline
    & \multicolumn{3}{c}{$\hat{\tau}_f$} & \multicolumn{3}{c}{$\hat{\tau}_o$} \\
  $n_x$  & 90\% & 95\% & 99\% & 90\% & 95\% & 99\% \\ 
  \hline
 100 & 0.937 & 0.968 & 0.974 & 0.729 & 0.786 & 0.832 \\ 
  500 & 0.931 & 0.971 & 0.998 & 0.854 & 0.912 & 0.954 \\ 
  1000 & 0.900 & 0.958 & 0.990 & 0.849 & 0.922 & 0.960 \\ 
  2000 & 0.890 & 0.947 & 0.987 & 0.886 & 0.947 & 0.970 \\ 
  \hline
    \end{tabular}
    \caption{Design 1. Coverage rates of the $90\%$, $95\%$ and $99\%$ confidence intervals. Results are for 1,000 draws.}
    \label{tab:MC switchers coverage rates}
\end{table}

%%%%%%%%%%%%%%%%% Summary Statistics Table %%%%%%%%%%%%%%%%%

\begin{table}
\centering
 \begin{tabular}{c c c c c c c}
    \hline \hline
    $n_x$  & Mean & Standard Error & MSE & Median & First Quartile  & Third Quartile  \\
    \hline
    \addlinespace[0.1cm]
      \multicolumn{7}{l}{\textbf{Oracle Estimator}} \\
100 & $>$ 1,000,000 & $>$ 1,000,000 & $>$ 1,000,000 & -0.060 & -1.732 & 1.469 \\ 
  500 & -0.011 & 6.502 & 42.287 & 0.006 & -0.715 & 0.775 \\ 
  1000 & 0.013 & 1.283 & 1.660 & -0.046 & -0.537 & 0.467 \\ 
  2000 & -0.020 & 0.577 & 0.339 & -0.039 & -0.371 & 0.303 \\

  \addlinespace[0.1cm]

    \multicolumn{7}{l}{\textbf{Feasible Estimator}} \\
100 & -0.569 & 23.006 & 529.515 & -0.311 & -1.167 & 0.490 \\ 
  500 & -0.391 & 10.890 & 118.681 & -0.103 & -0.663 & 0.432 \\ 
  1000 & -0.085 & 1.758 & 3.091 & -0.100 & -0.530 & 0.298 \\ 
  2000 & -0.075 & 0.533 & 0.285 & -0.071 & -0.395 & 0.258 \\ 

  \hline
    \end{tabular}
    \caption{Design 2. Summary statistics for the sampling distribution of the oracle and feasible estimators. Results are for 1,000 draws.}
    \label{tab:MC no defiers summary statistics}
\end{table}

%%%%%%%%%%%%%%%%%%%%% Densities Figure %%%%%%%%%%%%%%%%%%%%

%%%%%%%%%%%%%%%%% Coverage Rates Table %%%%%%%%%%%%%%%%%

\begin{table}
\centering
 \begin{tabular}{c c c c c c c}
    \hline \hline
    & \multicolumn{3}{c}{$\hat{\tau}_f$} & \multicolumn{3}{c}{$\hat{\tau}_o$} \\
  $n_x$  & 90\% & 95\% & 99\% & 90\% & 95\% & 99\% \\ 
  \hline
100 & 0.917 & 0.927 & 0.929 & 0.617 & 0.659 & 0.699 \\ 
  500 & 0.970 & 0.981 & 0.983 & 0.801 & 0.851 & 0.882 \\ 
  1000 & 0.966 & 0.994 & 0.997 & 0.853 & 0.910 & 0.948 \\ 
  2000 & 0.938 & 0.980 & 0.998 & 0.879 & 0.936 & 0.972 \\ 
  \hline
    \end{tabular}
    \caption{Design 2. Coverage rates of the $90\%$, $95\%$ and $99\%$ confidence intervals. Results are for 1,000 draws.}
    \label{tab:MC no defiers coverage rates}
\end{table}

\section{Empirical Application}\label{sec:application}

% For a given specification and data set, the sample analogs of the asymptotic weights (i.e. $s(X)\theta(x)$) can be explicitly calculated. Note that the expression for the finite sample estimand is more complicated than the asymptotic estimand, and does not reduce to a simple weighted average in the same way. With a single instrument, the sample `weight' for the covariate cell $X = x$ can be calculated as
% \begin{equation} \label{eq:TSLS weight}
%     s_n(x) \theta_n(x)  = \sum_{i = 1}^n \mathbbm{1}\{X_i = x\}D_i(Z_i - L_n[Z|X_i]) 
% \end{equation}
% where $\mathbbm{1}\{X_i = x\}$ is the indicator function and $L_n[\cdot|\cdot]$ is the finite sample projection of $Z$ on $X$. 

% \citet{Card1993} estimates the returns to education using data taken from the National Longitudinal Survey of Young Men. This survey began in 1966, and ran until 1981. The initial sample consisted of 5,225 men who were between 14 and 24 years of age in 1966. All variables are taken from the 1966 baseline survey and the 1976 follow-up. 

In this section, I apply the feasible reordered IV estimator to the design of \citet{Card1993}, which estimates the returns to education.
The outcome $Y$ is log hourly wage in 1976. $D$ is years of education. I binarise $D$ with the threshold set to 16 years of education.\footnote{As detailed in \citet{angristimbens1995} and \citet{marshall_2016}, coarsening the treatment is not benign. In particular, an instrument which is valid for the underlying treatment may violate the exclusion restriction for its coarsened counterpart. Hence, these results should not be compared directly to \citet{Card1993}, where the treatment is not binarised.} $Z$ is a binary variable that equals one for individuals who lived close to an accredited four-year college in 1966.\footnote{Specifically, if their local labour market in 1966 contained an accredited four year college.} Baseline controls are potential experience (defined as $\text{age} - \text{years of education} - 6$), a race dummy, and dummies for residence in the south and a standard metropolitan statistical area (SMSA) in 1976. A second specifications adds a dummy for residence in the South in 1966, and fixed effects for region of residence in 1966. The third further controls for each parents years of education. The fourth introduces a categorical variable constructed from both parents years of education. The final specification then adds controls for family structure at age 14. 

Each specification is estimated by two-stage least squares, and feasible reordered IV. The sample consists of 3,010 observations. When all conditioning covariates are included, there are 2,101 unique covariate combinations in the sample. As such, the saturated specification of Section \ref{sec:simple example} is unlikely to perform well, and I implement the semiparametric estimator proposed in Section \ref{sec:general case}. The expectation of $Z$ is specified as a linear function of all covariates. For the propensity score, I use the specification of Assumption \ref{assumption: propensity score functional form}. The MRC estimates are obtained by the Nelder-Mead polytype algorithm with multiple starting points. As in the simulation exercise of Section \ref{sec:monte carlo}, the starting points are the probit, logit and linear probability estimates, five random perturbations of each, and twenty random points. Standard errors are calculated using the formula \eqref{eq:standard error estimator}. 

Results are presented in Table \ref{tab:card estimates}. Each column corresponds to estimates for one set of controls. Standard errors are in parentheses. The two-stage least squares estimates are stable across specifications. For the second and fifth specifications, estimates are significant at the 10\% level. In contrast, the reordered IV estimates are unstable across specifications, and none are significant. Regardless of the variation used, estimates for the first two specifications are imprecise. 

\begin{table}[h]
\centering
\begin{tabular}{c|ccccc}
  \hline \hline
Estimator & & & & & \\ 
  \hline
TSLS & 1.786 & $1.392^*$ & 1.460 & 1.574 & $1.544^*$ \\ 
  & (1.147) & (0.836) & (0.893) & (0.959) & (0.889) \\ 

 Reordered IV & -1.257 & 0.492 & -2.558 & -3.155 & -1.591 \\ 
  & (5.569) & (2.108) & (2.720) & (2.880) & (2.435) \\ 
  \vspace{0.1cm}
Region Controls & No & Yes & Yes & Yes & Yes \\
Parental Education & No & No & Yes & Yes & Yes \\
Interacted Parental Education & No & No & No & Yes & Yes \\
Family Composition & No & No & No & No & Yes \\
 \hline
\end{tabular}\caption{Estimates}\label{tab:card estimates}
\end{table}

\section{Conclusion}\label{sec:conclusion}

This paper studies the reordered IV estimator suggested in \citet{sloczynski2026lineariv}, which allows for both compliers and defiers to be present. Implementing this estimator requires estimating for each covariate value whether switchers are compliers or defiers. I showed that, if these estimates are $\sqrt{n}$-consistent and a margin condition holds, then this estimation is costless in terms of asymptotic variance. I proposed a general estimator where switcher type is estimated semiparametrically, and showed that it is $\sqrt{n}$-consistent and asymptotically normal. In a simulation exercise, I found that the reordered IV estimator performs well, and resolves the negative weights problem encountered by conventional two-stage least squares. I applied the estimator to the data of \citet{Card1993}, and found that the difference between the conventional two-stage least squares and reordered IV estimates was large. 

The methods presented in this paper could be further developed in two ways. First, they can be extended to multivalued and continuous treatments and instruments. Second, this paper has adopted the rich covariates assumption that the expectation of $Z$ is a linear function of $X$. Modern estimators, such as that proposed in \citet{chernozhukov2018double} relax this assumption and use flexible machine learning methods to approximate the expectation function. Incorporating these flexible methods into the reordered IV estimator may be a promising direction for future research.
 
\bibliographystyle{ecta}  
\bibliography{bibliography.bib}

\begin{appendix}

\section{Omitted Derivations}

\subsection{Formula for $\tau_{tsls}$}\label{sec:beta derivation}

% \begin{equation*}
%     \tau_{tsls} = \frac{E[Y(Z - L[Z|X = x])]}{E[D(Z- L[Z|X = x])]}
% \end{equation*}
The denominator of \eqref{eq:tsls estimand} is decomposed as follows
\begin{align*}
    E[D(Z - L[Z|X = x])] &= E[D(Z - E[Z|X = x])]  \\
    \begin{split}&= E[\Pr(Z = 1|X = x) (1 - E[Z|X = x]) E[D|X = x, Z = 1] \\& \quad \quad- \Pr(Z = 0|X = x) E[Z|X = x] E[D|X = x, Z = 0]]\end{split}\\
    &= E[\text{Var}(Z|X = x)(E[D(1)|X = x,Z=1] - E[D(0)|Z = 0, X = x]) ] \\
    &= E[\text{Var}(Z|X = x)(E[D(1)|X = x] - E[D(0)|X = x]) ] \\
    &= E[\text{Var}(Z|X = x)(E[D(1) - D(0)|X = x]) ] \\
    &= E[s(X)\omega(x)]
\end{align*} 
The first equality uses Assumption \ref{Kolesar restrictions}. The second uses the law of iterated expectations. The third uses that $Z$ is binary, so $E[Z|X] = \Pr(Z = 1|X)$ and $\Pr(Z = 1|X)\Pr(Z = 0|X) = \text{Var}(Z|X)$. The fourth equality follows from Assumption \ref{assumption:LATE identifying assumptions} (ii). As $D(Z)$ and $Z$ are independent conditional on $X$, $E[D(z)|Z = z, X = x] = E[D(z)|X = x]$. The final equality holds by the definitions of $\omega(x)$ and $s(X)$. Under Assumption \ref{assumption:LATE identifying assumptions} (iii) $E[D(1) - D(0)|X = x]$ is either $\Pr(D(1) > D(0)|X = x)$ or $-\Pr(D(0) > D(1)|X = x)$, which is equivalent to $\Pr(D(1) \neq D(0)|X = x)$ multiplied by $s(X)$. 

For the numerator of \eqref{eq:tsls estimand} 
\begin{align*}
    E[Y(Z - L[Z|X = x])] &=E[Y(Z - E[Z|X = x])] \\
    &=E[(Y(0) + D(Y(1) - Y(0)))(Z - E[Z|X = x])] \\
    &=E[E[D(Y(1) - Y(0))(Z - E[Z|X = x]|X = x]] \\
    \begin{split}&=E[\text{Var}(Z|X = x) (E[D(Y(1) - Y(0))|X = x,Z = 1] \\&\quad\quad- E[D(Y(1) - Y(0))|X = x,Z = 0])] \end{split}\\
     &=E[\text{Var}(Z|X = x) E[(D(1) - D(0))(Y(1) - Y(0))|X = x]] \\
     &=E[s(X) \omega(x) \tau(x)] 
\end{align*}
The first equality uses Assumption \ref{Kolesar restrictions}. The second follows as $Y = DY(1) + (1 - D)Y(0)$. The third holds as $E[Y(0)(Z - E[Z|X=x])|X=x] = E[Y(0)|X=x]E[Z- E[Z|X=x]|X=x] = 0$, where I use the conditional independence of $Y(0)$ and $Z$. For the fifth equality, we have $E[D(Y(1) - Y(0))|X=x, Z = z] = E[D(z)(Y(1) - Y(0))|X=x, Z = z]$, which conditional independence then implies is equal to $E[D(z)(Y(1) - Y(0))|X=x]$. By Assumption \ref{assumption:LATE identifying assumptions} (iii), $E[(D(1) - D(0))(Y(1) - Y(0))|X=x]$ is either $\Pr(D(1) > D(0)|X=x)E[Y(1) - Y(0)|X=x, D(1) > D(0)]$ or $-\Pr(D(0) > D(1)|X=x)E[Y(1) - Y(0)|X=x, D(0) > D(1)]$, which is equivalent to $\Pr(D(1) \neq D(0)|X=x)\tau(x)$ multiplied by $s(X)$. 

\subsection{Derivation of $\tau_{r}$}\label{sec:sign corrected estimator derivation}

Consider the denominator of \eqref{eq:tau sign corrected}
\begin{align*}
    E[Ds(X)(Z - L[Z|X = x])] &= E[Ds(X)(Z - E[Z|X = x])]  \\
    \begin{split}&= E[\Pr(Z = 1|X = x) s(X)(1 - E[Z|X = x]) E[D|X = x, Z = 1] \\& \quad \quad- \Pr(Z = 0|X = x)s(X) E[Z|X = x] E[D|X = x, Z = 0]]\end{split}\\
    &= E[\text{Var}(Z|X = x)s(X)(E[D(1)|X = x,Z=1] - E[D(0)|Z = 0, X = x]) ] \\
    &= E[\text{Var}(Z|X = x)s(X)(E[D(1)|X = x] - E[D(0)|X = x]) ] \\
    &= E[\text{Var}(Z|X = x)s(X)(E[D(1) - D(0)|X = x]) ] \\
    &= E[s(X)^2\omega(x)] \\
    &= E[\omega(x)]
\end{align*} 
The penultimate equality uses that $E[D(1) - D(0)|X = x] = \Pr(D(1) > D(0)|X = x) - \Pr(D(1) < D(0)|X = x) = s(X)|p(x,1) - p(x,0)|$.

For the numerator of \eqref{eq:tau sign corrected},
\begin{align*}
    E[Ys(X)(Z - L[Z|X = x])] &=E[Ys(X)(Z - E[Z|X = x])] \\
    &=E[(Y(0) + D(Y(1) - Y(0)))s(X)(Z - E[Z|X = x])] \\
    &=E[E[D(Y(1) - Y(0))(Z - E[Z|X = x]|X = x]] \\
    \begin{split}&=E[\text{Var}(Z|X = x)s(X) (E[D(Y(1) - Y(0))|X = x,Z = 1] \\&\quad\quad- E[D(Y(1) - Y(0))|X = x,Z = 0])] \end{split}\\
     &=E[\text{Var}(Z|X = x)s(X) E[(D(1) - D(0))(Y(1) - Y(0))|X = x]] \\
     &=E[s(X)^2 \omega(x) \tau(x)] \\
     &=E[\omega(x) \tau(x)]
\end{align*}

\section{Proofs}\label{appendix:generic propensity score estimator proofs}

\subsection{Additional Assumptions}

The following Assumptions collects regularity conditions needed for the proofs of Theorems \ref{theorem:estimator asymptotic normality}, \ref{theorem:oracle variance} and \ref{theorem:general reordered IV}. 
\begin{assumption}[Theorem \ref{theorem:estimator asymptotic normality} Regularity Conditions]\label{assumption:estimator regularity conditions} $\left.\right.$\par
\begin{enumerate}[(i)]
    \item The data $(X,Y,D,Z)$ is an iid sample.
    \item $E[Ds(X)(Z - X^T\gamma)] > 0$
    \item $E[XX^T] = \Sigma_X$, where $\Sigma_X$ is positive definite. 
    \item $\gamma \in \Gamma$ where $\Gamma$ is a compact subset of $\mathbb{R}^{d_x}$. $\tau_r \in \mathcal{T}_r$, where $\mathcal{T}_r$ is a compact subset of $\mathbb{R}$. 
    \item The moments  $E[||X||^2]$, $E[Y^2]$ and $E[Y^2\cdot||X||^2]$ are finite.
    \item There exists a universal constant $C$ such that for any $t \in [0,1]$, the expectations of  $||X||$, $|Y|\cdot||X||$, $Y^2$ and $|\tau(X)|$ conditional on $|\Delta p(X)| \leq t$ are bounded by $C$.
\end{enumerate}
\end{assumption}
 
\begin{assumption}[Theorem \ref{theorem:oracle variance} Regularity Conditions]\label{assumption:variance regularity conditions}$\left.\right.$
\begin{enumerate}[(i)]
    \item $E[||X||^4] < \infty$
    \item $E[|Y|\cdot ||X||^3] < \infty$
\end{enumerate}
\end{assumption}

\subsection{Notation}

% Let $\gamma$ be the true value of $\gamma$, so that $x^T\gamma = E[Z|X=x]$. Let $p(X,Z)$ be the true propensity score function, and $s(x) = \mathbbm{1}\{p(x,1) > p(x,0)\}$. 
Let $E_n[\cdot]$ be the empirical expectation operator and $\mathbb{G}_n(\cdot)$ be the empirical process operator. For a generic variable $X$, $E_n[X] = \sum_{i = 1}^n X_i / n$ and $\mathbb{G}_n(X) = \sqrt{n}(E_n(X) - E(X))$.  Let $||\cdot||_{\mathcal{F}}$ denote the Frobenius norm, so that for a matrix $A$, $||A||_{\mathcal{F}} =  \sqrt{\text{trace}(AA^T)}$. $C$ is used to denote a generic constant.

Define the errors
\begin{align*}
    &e_Y = Y - \tau_rD, \\
    &e_Z = Z - X^T\gamma,
\end{align*}
and the moment conditions, 
\begin{align*}
    &m^{e_Y}(\tilde{s},\tilde{\gamma}) = e_Y\tilde{s}(X)(Z - X^T\tilde{\gamma}), \\
    &m^D(\tilde{s}, \tilde{\gamma}) = D\tilde{s}(X)(Z - X^T\tilde{\gamma}),
\end{align*}
where $\tilde{s}(X)$ and $\tilde{\gamma}$ are generic values for the sign function and the parameters of the linear projection of $Z$ on $X$. Notice that
\begin{equation}\label{eq:moment condition zero relation}
    \tau_r = \frac{E[Ys(X)(Z - X^T\gamma)]}{E[Ds(X)(Z - X^T\gamma)]} \implies 0 = \frac{E[e_Ys(X)(Z - X^T\gamma)]}{E[Ds(X)(Z - X^T\gamma)]} \implies E[m^{e_Y}(s,\gamma)] = 0.
\end{equation}
Finally, write 
% \begin{equation*}
%     ||\hat{p} - p||_{\infty} = \sup_{x \in \mathcal{X}, z \in \{0,1\}} |\hat{p}(x,z) - p(x,z)|
% \end{equation*}
% and let 
\begin{equation*}
    \Delta p(x) = p(x,1) - p(x,0).
\end{equation*}

\subsection{Proof of Theorem \ref{theorem:estimator asymptotic normality}}

Under Assumption \ref{Kolesar restrictions}, $\hat{\gamma}$ is the linear projection of $Z$ on $X$. Let $\mathbf{X}$ be a matrix formed by stacking $X$, $\Sigma_{X} = \mathbf{X}^T\mathbf{X}$, and $\mathbf{e}_Z$ is a vector that collects $e_Z$. Then $(\hat{\gamma} - \gamma) = (\mathbf{X}^T\mathbf{X})^{-1}\mathbf{X}^T\mathbf{e}_Z$. From Assumption \ref{assumption:estimator regularity conditions} (i) and (iv),
\begin{equation} \label{eq:gamma asymptotic linearity}
    \sqrt{n}(\hat{\gamma} - \gamma) = \left(\frac{\mathbf{X}^T\mathbf{X}}{n}\right)^{-1} \frac{\mathbf{X}^T\mathbf{e}_Z}{\sqrt{n}} + o_p(1), 
\end{equation}
where $\mathbf{X}^T\mathbf{e}_Z / \sqrt{n} = O_p(1)$ by the Lindeberg-Feller CLT. 

Consider the oracle estimator. $\sqrt{n}(\hat{\tau}_o - \tau_r)$ can be decomposed as
\begin{align*}
    \sqrt{n}(\hat{\tau}_o - \tau_r) &= \sqrt{n}\frac{E_n[m^{e_Y}(s,\hat{\gamma})]}{E_n[m^D(s, \hat{\gamma})]}, \\
    &= 
    \frac{\mathbb{G}_n[m^{e_Y}(s,\hat{\gamma})] + \sqrt{n}E[m^{e_Y}(s,\hat{\gamma}) - m^{e_Y}(s,\gamma)]}{E_n[m^D(s, \hat{\gamma})]},
\end{align*}
where the second line uses \eqref{eq:moment condition zero relation}. Lemma \ref{lemma:oracle empirical processes} establishes the convergence of the empirical process $\mathbb{G}_n(m^{e_Y}(s, \hat{\gamma})$ to $\mathbb{G}_n(m^{e_Y}(s, \gamma))$. Using this, the form of $m^{e_Y}(s,\gamma)$, and \eqref{eq:gamma asymptotic linearity},
\begin{equation}
    \sqrt{n}(\hat{\tau}_o - \tau_r) 
      = \frac{\mathbb{G}_n(m^{e_Y}(s, \gamma)) - E[e^Y s(X) X]^T (\mathbf{X}^T\mathbf{X})^{-1} \mathbf{X}^T\mathbf{e}_Z / \sqrt{n}}{E_n[m^D(s, \hat{\gamma})]} + o_p(1)
\end{equation}
Furthermore, using \eqref{eq:moment condition zero relation} and the definition of $e_Z$
\begin{equation*}
    \mathbb{G}_n(m^{e_Y}(s, \gamma)) = \sqrt{n}\left(E_n[m^{e_Y}(s,\gamma)] - E[m^{e_Y}(s,\gamma)]\right) 
    =\sqrt{n}E_n[e_Ys(X)e_Z],
\end{equation*}
so
\begin{equation}\label{eq:limiting influence function}
     \sqrt{n}(\hat{\tau}_o - \tau_r) 
    = \frac{\sqrt{n}E_n[e_Y s(X) e_Z] -  E[e_Ys(X)X]^T(\mathbf{X}^T\mathbf{X})^{-1} \mathbf{X}^T\mathbf{e}_Z / \sqrt{n}}{E_n[m^D(s, \hat{\gamma})]}  + o_p(1).
\end{equation}

The vector $(e_Ys(X)e_Z, Xe_Z)$ is mean zero and has covariance matrix
\begin{equation*}
    \Omega = E\left[\begin{pmatrix}
       e_Y s(X) e_Z \\
        Xe_Z
    \end{pmatrix}\begin{pmatrix}
       e_Y s(X) e_Z \\
        Xe_Z
    \end{pmatrix}^T \right]
\end{equation*}
 By the Cramer-Wold device and the Lindeberg-Feller CLT, $(e_Ys(X)e_Z, Xe_Z)$ is normally distributed. By Lemma \ref{lemma:oracle denominator convergence}, $E_n[m^D(s,\hat{\gamma})] \xrightarrow{p} E[m^D(s,\gamma)]$. Applying Slutsky's Theorem to \eqref{eq:limiting influence function}, 
\begin{equation*}
     \sqrt{n}(\hat{\tau}_o - \tau_r)  \xrightarrow{d} N(0, \sigma_{\tau_o})
\end{equation*}
with
\begin{equation*}
    \sigma_{\tau_o} = \sqrt{E[m^D(s, \gamma)]^{-2}\begin{pmatrix}
        1 \\
        -E[e_Y s(X) X]^T \Sigma_{X}^{-1}
    \end{pmatrix}^T\Omega\begin{pmatrix}
        1 \\
        -E[e_Y s(X) X]^T \Sigma_{X}^{-1}
    \end{pmatrix}}
\end{equation*}
% \begin{equation*}
%    \xi = \frac{1}{E[m^D(s, \gamma)]}\begin{pmatrix}
%         1 \\
%         -\tau_r \\
%         -E[(Y - \tau_r D)s(X)X]^T \Sigma_{X}^{-1}
%     \end{pmatrix}
% \end{equation*}

For the feasible estimator, $\sqrt{n}(\hat{\tau}_f - \tau_r)$, can be decomposed as
\begin{align*}
    \sqrt{n}(\hat{\tau}_f - \tau_r) 
   &= \frac{\mathbb{G}_n(m^{e_Y}(\hat{s}, \hat{\gamma})) + \sqrt{n}E[m^{e_Y}(\hat{s},\hat{\gamma}) - m^{e_Y}(s, \gamma)]}{E_n[m^D(\hat{s}, \hat{\gamma})]}
\end{align*}
By Lemma \ref{lemma:mean value expansions},  $\sqrt{n}(E[m^D(\hat{s},\hat{\gamma}) - m^D(s, \gamma)]) = \sqrt{n} E[Ds(X) X]^T (\gamma - \hat{\gamma}) + o_p(1)$ and $\sqrt{n}(E[m^{e_Y}(\hat{s},\hat{\gamma}) - m^{e_Y}(s, \gamma)]) = \sqrt{n} E[e_Ys(X) X]^T (\gamma - \hat{\gamma}) + o_p(1)$. Lemma \ref{lemma:empirical processes} shows that $\mathbb{G}_n(m^{e_Y}(\hat{s}, \hat{\gamma})) = \mathbb{G}_n(m^{e_Y}(s, \gamma)) + o_p(1)$. Hence
\begin{align*}
    \sqrt{n}(\hat{\tau}_f - \tau_r) 
    &= \frac{\mathbb{G}_n(m^{e_Y}(s, \gamma)) - E[e_Ys(X)X]^T(\mathbf{X}^T\mathbf{X})^{-1} \mathbf{X}^T\mathbf{e}_Z / \sqrt{n}}{E_n[m^D(\hat{s}, \hat{\gamma})]} + o_p(1)
\end{align*}
which differs from the oracle estimator only in that $E[m^D(\hat{s},\hat{\gamma})]$ replaces $E[m^D(s,\hat{\gamma})]$. Lemmas \ref{lemma:mean value expansions} and \ref{lemma:empirical processes} establish the conditions such that Lemma \ref{lemma:denominator convergence} can still be applied. The result follows by this lemma and the same argument as the oracle estimator. 

\begin{lemma}\label{lemma:oracle empirical processes}
Suppose that Assumptions \ref{assumption:LATE identifying assumptions}, \ref{Kolesar restrictions}, and  \ref{assumption:estimator regularity conditions} hold
\begin{enumerate}[(i)]
\item $ \mathbb{G}_n(m^{e_Y}(s, \hat{\gamma})) = \mathbb{G}_n(m^{e_Y}(s, \gamma)) + o_p(1)$
    \item $\mathbb{G}_n(m^D(s, \hat{\gamma})) = \mathbb{G}_n(m^D(s, \gamma)) + o_p(1)$ 
\end{enumerate}
\end{lemma}

For claim (i), first write
\begin{align*}
&\mathbb{G}_n(m^{e_Y}(s, \hat{\gamma})) -  \mathbb{G}_n(m^{e_Y}(s, \gamma)) \\
&= \sqrt{n}\left(E_n[m^{e_Y}(s, \hat{\gamma}) - m^{e_Y}(s,\gamma)] - E[m^{e_Y}(s, \hat{\gamma}) - m^{e_Y}(s,\gamma)] \right) \\
&=\sqrt{n}(E_n[e_Y s(X)X] - E[e_Y s(X)X])^T(\gamma - \hat{\gamma}) 
\end{align*}
By Assumption \eqref{assumption:estimator regularity conditions},
\begin{align*}
    &||E[e_Y s(X)X]|| \leq E[||e_Y||X] \leq E[|Y|\cdot||X||] + \tau_r E[||X||] < \infty \\
    &||E[e_Y s(X)X(e_Y s(X)X)^T]||_{\mathcal{F}} \leq E[e_Y^2 ||XX^T||_{\mathcal{F}}] \leq E[Y^2 ||X||^2] + \tau_r^{2}E[||X||^2] < \infty
\end{align*}
Hence, $E_n[e_Y s(X)X] - E[e_Y s(X)X]$ is an average of mean zero vectors with a finite covariance matrix. By the Lindeberg-Levy CLT, $\sqrt{n}(E_n[Ds(X)X] - E[Ds(X)X])$ is $O_p(1)$. The claim follows as $||\hat{\gamma} - \gamma|| = o_p(1)$. 

The argument for claim (ii) follows the same steps. In this case, I apply a CLT to $\sqrt{n}(E_n[D s(X)X] - E[D s(X)X])$. Since $|Ds(X)X| \leq |X|$, the finiteness of the mean and covariance matrix is immediate. 

\begin{lemma}\label{lemma:oracle denominator convergence} Suppose that Assumptions \ref{assumption:LATE identifying assumptions}, \ref{Kolesar restrictions}, and  \ref{assumption:estimator regularity conditions} hold
\begin{equation*}
    E_n[m^D(s, \hat{\gamma})] = E[m^D(s,\gamma)] + o_p(1)
\end{equation*}
\end{lemma}

\begin{align*}
    E_n[m^D(s, \hat{\gamma})] - E[m^D(s,\gamma)] &= E_n[m^D(s, \hat{\gamma}) - E[m^D(s,\hat{\gamma})]] + E[m^D(s, \hat{\gamma}) - m^D(s,\gamma)] \\
&=n^{-1/2}\mathbb{G}_n(m^D(s,\hat{\gamma}))  + n^{-1/2}\sqrt{n} E[m^D(s,\hat{\gamma}) - m^D(s,\gamma)] \\
&=n^{-1/2}\mathbb{G}_n(m^D(s,\gamma)) + n^{-1/2} E[Ds(X) X]^T \sqrt{n} (\gamma - \hat{\gamma}) + o_p(1) \\
&=n^{-1/2}O_p(1) + n^{-1/2}O_p(1) + o_p(1) \\
&=o_p(1)
\end{align*}
The third line uses the result of Lemma \ref{lemma:oracle empirical processes}. For the fourth, $\mathbb{G}_n(m^D(s,\gamma))$ is $O_p(1)$ by the Lindeberg-Levy CLT, $\sqrt{n} (\hat{\gamma} - \gamma)$ is $O_p(1)$ by the Lindeberg-Feller CLT, and $||E[Ds(X)X]|| \leq E[||X||] < \infty$ by Assumption \ref{assumption:estimator regularity conditions}.

\begin{lemma}\label{lemma:mean value expansions} Suppose that Assumptions \ref{assumption:LATE identifying assumptions} -  \ref{assumption:margin condition} and  \ref{assumption:estimator regularity conditions} hold
\begin{enumerate}[(i)]
 \item $  \sqrt{n} E[m^{e_Y}(\hat{s}, \hat{\gamma}) - m^{e_Y}(s, \gamma)] = -\sqrt{n}E[e_Ys(X)X]^T(\hat{\gamma} - \gamma) + o_p(1)$
    \item $\sqrt{n} E[m^D(\hat{s}, \hat{\gamma}) -m^D(s, \gamma)])  = -\sqrt{n} E[Ds(X) X]^T (\hat{\gamma} - \gamma) + o_p(1)$
\end{enumerate}
\end{lemma}

For claim (i),
\begin{equation*}
    \sqrt{n}E[m^{e_Y}(\hat{s},\hat{\gamma}) - m^{e_Y}(s,\gamma)] = \sqrt{n}E[m^{e_Y}(s,\hat{\gamma}) - m^{e_Y}(s,\gamma)] - \sqrt{n}\mathcal{A}_1 + \sqrt{n}\mathcal{A}_2
\end{equation*}
with 
\begin{align*}
    \mathcal{A}_1 &= E[e_Y(\hat{s}(X) - s(X))X^T(\hat{\gamma} - \gamma)], \\
    \mathcal{A}_2 &=  E[e_Y(\hat{s}(X) - s(X))(Z - X^T\gamma)],
\end{align*}
Each of these terms is $o_p(1)$. For $\mathcal{A}_1$,
\begin{align*}
    |\mathcal{A}_1| &\leq E[|e_Y(\hat{s}(X) - s(X))X^T(\hat{\gamma} - \gamma)|] \\
    &\leq E[(|Y| + |\tau_r|D)\mathbbm{1}\{\hat{s}(X) \neq s(X)\} |X^T(\hat{\gamma} - \gamma)|] \\
    &\leq E[\mathbbm{1}\{|\Delta p(X)| \leq 2||\hat{p} - p||_\infty\}(|Y| + |\tau_r|)||X||]\cdot||\hat{\gamma} - \gamma|| \\
    &\leq C\Pr(|\Delta p(x)| \leq 2||\hat{p} - p||_\infty) ||\hat{\gamma} - \gamma|| \\
    &\leq C ||\hat{p} - p||_\infty^{\zeta} ||\hat{\gamma} - \gamma|| \\
    &=O_p(n^{-(1 + \zeta)/2}).
\end{align*}
The third line holds as $X^T(\hat{\gamma} - \gamma)$ is a scalar, so $|X^T(\hat{\gamma} - \gamma)| = ||X^T(\hat{\gamma} - \gamma)||$. The Cauchy-Schwarz inequality then gives the inequality. The fourth line uses Assumption \ref{assumption:estimator regularity conditions}. As $\zeta > 0$,  $\sqrt{n}|\mathcal{A}_1| = O_p(n^{-\zeta/2}) = o_p(1)$. 

For $\mathcal{A}_2$,
\begin{align*}
    |\mathcal{A}_2| &= | E[(\hat{s}(X) - s(X))E[e_Y(Z - X^T\gamma)|X]]| \\
    &=|E[(\hat{s}(x) - s(x))\text{Var}(Z|X = x)\Delta p(x)(\tau(x) - \tau_r)]| \\
    &\leq CE[\mathbbm{1}\{\hat{s}(x) \neq s(x)\}|\Delta p(x)|(|\tau(x)| + |\tau_r|)] \\
    &\leq CE[\mathbbm{1}\{|\Delta p(x)| \leq 2||\hat{p} - p||_{\infty} \}|\Delta p(x)|(|\tau(x)| + |\tau_r|)] \\
    &\leq C ||\hat{p} - p||_{\infty} \Pr(|\Delta p(x)| \leq 2||\hat{p} - p||_{\infty}) \\
    &\leq C ||\hat{p} - p||_{\infty}^{1 + \zeta} \\
    &=O_p(n^{-(1 + \zeta) / 2}).
\end{align*}
The second line follows from the first as
\begin{equation*}
    E[e_Y(Z - X^T\gamma)|X] = E[Y(Z - X^T\gamma)|X] - \tau_rE[D(Z - X^T\gamma)|X] = \text{Var}(Z|X)\Delta p(X) (\tau(X) - \tau_r).
\end{equation*}
The fifth line uses $\tau(x)$ Assumption \ref{assumption:estimator regularity conditions}. It follows that $\sqrt{n}\mathcal{A}_2 = O_p(n^{-\zeta/2}) = o_p(1)$.

For claim (ii), the decomposition is similar. The additional terms are
\begin{align*}
     \mathcal{B}_1 &= E[D(\hat{s}(X) - s(X))X^T(\hat{\gamma} - \gamma)] \\
    \mathcal{B}_2 &=  E[D(\hat{s}(X) - s(X))(Z - X^T\gamma)]
\end{align*}

For $\mathcal{B}_1$, 
\begin{equation*}
    |\mathcal{B}_1| = |E[D(\hat{s}(X) - s(X))X^T(\hat{\gamma} - \gamma)]| \leq E[|\mathbbm{1}\{\hat{s}(X) \neq s(X)\}|X^T(\hat{\gamma} - \gamma)|].
\end{equation*}
The remaining steps are identical to the proof for $\mathcal{A}_1$.  

For $\mathcal{B}_2$, 
\begin{align*}
    |\mathcal{B}_2| 
    &=|E[(\hat{s}(X) - s(X))E[D(Z - X^T\gamma)|X]]|
   \leq C E[\mathbbm{1}\{\hat{s}(X) \neq s(X)\}|\Delta p|]
\end{align*}
The claim follows by the same argument as $\mathcal{A}_2$.

\begin{lemma}\label{lemma:stochastic equicontinuity}
Suppose that Assumptions \ref{Kolesar restrictions}, \ref{assumption:VC class}, and \ref{assumption:estimator regularity conditions} hold.
\begin{enumerate}[(i)]
    \item Consider the pseudometric
    \begin{equation*}
        \rho^{e_Y}((s^\prime, \gamma^\prime),(s^{\prime\prime},\gamma^{\prime\prime})) = E[(m^{e_Y}(s^\prime,\gamma^\prime) - m^{e_Y}(s^{\prime\prime},\gamma^{\prime\prime}))^2]^{1/2}
    \end{equation*}
    For every $\eta > 0, \epsilon > 0$, there exists $\xi > 0$ such that
    \begin{equation*}
        \lim_{n \rightarrow \infty} \Pr\left(\sup_{(s^\prime,s^{\prime\prime}) \in \mathcal{S}^2,(\gamma^\prime,\gamma^{\prime\prime}) \in \Gamma^2:\rho^{e_Y}((s^\prime,\gamma^\prime),(s^{\prime\prime},\gamma^{\prime\prime})) < \xi} |\mathbb{G}_n(m^{e_Y}(s^\prime,\gamma^\prime)) - \mathbb{G}_n(m^{e_Y}(s^{\prime\prime},\gamma^{\prime\prime}))| > \eta \right) < \epsilon
    \end{equation*}
    \item Consider the pseudometric
    \begin{equation*}
         \rho^{D}((s^\prime, \gamma^\prime),(s^{\prime\prime},\gamma^{\prime\prime})) = E[(m^{D}(s^\prime,\gamma^\prime) - m^{D}(s^{\prime\prime},\gamma^{\prime\prime}))^2]^{1/2}
    \end{equation*}
     For every $\eta > 0, \epsilon > 0$, there exists $\xi > 0$ such that
      \begin{equation*}
        \lim_{n \rightarrow \infty} \Pr\left(\sup_{(s^\prime,s^{\prime\prime}) \in \mathcal{S}^2,(\gamma^\prime,\gamma^{\prime\prime}) \in \Gamma^2:\rho^{D}((s^\prime,\gamma^\prime),(s^{\prime\prime},\gamma^{\prime\prime})) < \xi} |\mathbb{G}_n(m^{D}(s^\prime,\gamma^\prime)) - \mathbb{G}_n(m^{D}(s^{\prime\prime},\gamma^{\prime\prime}))| > \eta \right) < \epsilon
    \end{equation*}
\end{enumerate}
\end{lemma}

Both claims can be shown by verifying Assumptions A, B, and C of Theorem 1 of \citet{andrews1994empirical}. Assumption C is satisfied as the data are i.i.d. To verify Assumptions A and B for claim (i), consider the function class
\begin{equation*}
       \mathcal{M}^{e_Y} \coloneqq \{m^{e_Y}(s,\gamma):s \in \mathcal{S}, \gamma \in \Gamma\}, \\
\end{equation*}
As $\Gamma$ is compact and $\tau_r$ is finite
\begin{equation*}
    |(Y - \tau_rD)s(X)(Z - X^T\gamma)| = |Y - \tau_r D||Z - X^T\gamma| \leq (|Y| + C)(1 + ||X||C)  
\end{equation*}
Hence, this function class possesses a measurable envelope. Assumption B then holds as the data are i.i.d. For Assumption A, any $m^{e_Y}(s,\gamma)$ can be written as $f \times s$ for some $f$ in the function class $\mathcal{F} \coloneqq \{(Y - \tau_r D)(Z - X^T\gamma):\gamma \in \Gamma\}$ and $s \in \mathcal{S}$, with $\mathcal{S}$ as defined in Assumption \ref{assumption:VC class}. $\mathcal{F}$ is a finite-dimensional vector space of measurable functions so, by Lemma 2.6.16 of \citet{vandervaart2023}, it is a VC-subgraph class of functions. $\mathcal{S}$ is a VC-class by Assumption \ref{assumption:VC class}. By Theorem 2.6.7 of \citet{vandervaart2023}, the uniform covering numbers of $\mathcal{S}$ and $\mathcal{F}$ are finite, so they satisfy Assumption A. Theorem 3 of \citet{andrews1994empirical} then implies that $m^D(s,\gamma)$ satisfies Assumption A. 

For claim (ii), consider the function class 
\begin{align*} 
    &\mathcal{M}^D = \{m^D(s,\gamma): s= \mathbbm{1}\{p(x,1) > p(x,0)\}, p \in \mathcal{P}, \gamma \in \Gamma\} \notag.
\end{align*}
The envelope for this function class is $(1 + ||X||C)$, and Assumptions A and B can be verified in the same manner. 

\begin{lemma}\label{lemma:empirical processes}
Suppose that Assumptions \ref{assumption:LATE identifying assumptions} -  \ref{assumption:margin condition} and Assumption \ref{assumption:estimator regularity conditions} hold.
\begin{enumerate}[(i)]
 \item $ \mathbb{G}_n(m^{e_Y}(\hat{s}, \hat{\gamma})) = \mathbb{G}_n(m^{e_Y}(s, \gamma)) + o_p(1)$
    \item $\mathbb{G}_n(m^D(\hat{s}, \hat{\gamma})) = \mathbb{G}_n(m^D(s, \gamma)) + o_p(1)$ 
\end{enumerate}
\end{lemma}

For claim (i), consider $E[(m^{e_Y}(\hat{s}, \hat{\gamma}) -  m^{e_Y}(s, \gamma))^2]$.
\begin{align*}
E[(m^{e_Y}(\hat{s}, \hat{\gamma}) - m^{e_Y}(s, \gamma))^2]
&=E[e_Y^2(\hat{s}(X)X^T(\gamma - \hat{\gamma}) + (\hat{s}(X) - s(X))(Z - X^T\gamma))^2] \\
&\leq CE[e_Y^2 (X^T(\gamma - \hat{\gamma}))^2] + CE[e_Y^2((\hat{s}(X) - s(X))(Z - X^T\gamma))^2] \\ 
    &\leq CE\left[(Y^2 + \tau_r^{2})||X||^2\right]||\gamma - \hat{\gamma}||^2  + CE\left[(Y^2 + \tau_r^{2})\mathbbm{1}\{\hat{s}(X) \neq  s(X)\}\right]  \\
    &\leq C||\gamma - \hat{\gamma}||^2  + C\Pr\left(|\Delta p(x)| \leq 2||\hat{p} - p||_{\infty}\right)  \\
      % &=C||\gamma - \hat{\gamma}||^2  + CE\left[\mathbbm{1}\{|\Delta p(x)| \leq 2||\hat{p} - p||_{\infty}\}\text{Var}(Z|X = x)\left(p(x,0) + \Pr(Z = 0|X = x)\Delta p(x)\right)\right] \\
      % &\leq C||\gamma - \hat{\gamma}||^2  + CE\left[\mathbbm{1}\{|\Delta p(x)| \leq 2||\hat{p} - p||_{\infty}\}\right] \\
      &\leq  C||\gamma - \hat{\gamma}||^2  + C||\hat{p} - p||_{\infty}^\zeta \\
      &=o_p(1).
\end{align*}
The third inequality holds as $Z-X^T\gamma = Z - E[Z|X]$, which is bounded in magnitude by 1. The fourth line uses Assumption \ref{assumption:estimator regularity conditions}. For the fifth inequality, I use the magin condition. The last line holds as $||\hat{\gamma} - \gamma|| = o_p(1)$, $||\hat{p} - p||_{\infty} = o_p(1)$ and $\zeta > 0$. This implies that $\rho^D((\hat{s},\hat{\gamma}),(s,\gamma)) = o_p(1)$, where $\rho^{e_Y}(\cdot,\cdot)$ is a pseudometric introduced in Lemma \ref{lemma:stochastic equicontinuity}. The remaining steps are a standard argument. Fix $\eta > 0$ and $\epsilon > 0$,
\begin{align*}
    &\Pr(|\mathbb{G}_n(m^{e_Y}(\hat{s}, \hat{\gamma})) - \mathbb{G}_n(m^{e_Y}(s, \gamma))| > \eta) \\
    &\leq \Pr(\rho^{e_Y}((\hat{s},\hat{\gamma}),(s,\gamma)) \geq \xi) + \Pr(|\mathbb{G}_n(m^{e_Y}(\hat{s}, \hat{\gamma})) - \mathbb{G}_n(m^{e_Y}(s, \gamma)|) > \eta,\rho^{e_Y}((\hat{s},\hat{\gamma}),(s,\gamma)) < \xi) \\
    \begin{split}&\leq \Pr(\rho^{e_Y}((\hat{s},\hat{\gamma}),(s,\gamma)) \geq \xi) \\ & \quad \quad+ \Pr\left(\sup_{(s^\prime,s^{\prime\prime}) \in \mathcal{S}^2,(\gamma^\prime,\gamma^{\prime\prime}) \in \Gamma^2:\rho^{e_Y}((s^\prime,\gamma^\prime),(s^{\prime\prime},\gamma^{\prime\prime})) < \xi} |\mathbb{G}_n(m^{e_Y}(s^\prime,\gamma^\prime) - \mathbb{G}_n(m^{e_Y}(s^{\prime\prime},\gamma^{\prime\prime}))| > \eta \right).\end{split}
\end{align*}
The first inequality holds by the union bound. By the above argument and Lemma \ref{lemma:stochastic equicontinuity}, there exist $\xi$ and $N$ such that, for all $n > N$, both terms are smaller than $\epsilon / 2$. As this argument holds for any $\eta$ and $\epsilon$, $\mathbb{G}_n(m^{e_Y}(\hat{s}, \hat{\gamma})) - \mathbb{G}_n(m^{e_Y}(s, \gamma))$ is $o_p(1)$.

For claim (ii), as $D$ is binary,
\begin{align*}
E[(m^D(\hat{s}, \hat{\gamma}) - m^D(s, \gamma))^2]
&=E[D^2(\hat{s}(X)X^T(\gamma - \hat{\gamma}) + (\hat{s}(X) - s(X))(Z - X^T\gamma))^2] \\
&\leq E[(\hat{s}(X)X^T(\gamma - \hat{\gamma}) + (\hat{s}(X) - s(X))(Z - X^T\gamma))^2],
\end{align*}
and the rest of the argument proceeds as above. 

\begin{lemma}\label{lemma:denominator convergence} Suppose that Assumption \ref{assumption:estimator regularity conditions} holds. If
\begin{equation*}
    \mathbb{G}_n(m^D(\hat{s},\hat{\gamma})) = \mathbb{G}_n(m^D(s,\gamma)) + o_p(1),
\end{equation*}
and
\begin{equation*}
    \sqrt{n} E[m^D(\hat{s}, \hat{\gamma}) -m^D(s, \gamma)])  = -\sqrt{n} E[Ds(X) X]^T (\hat{\gamma} - \gamma) + o_p(1),
\end{equation*}
then
\begin{equation*}
    E_n[m^D(\hat{s}, \hat{\gamma})] = E[m^D(s,\gamma)] + o_p(1).
\end{equation*}
\end{lemma}
\begin{align*}
    E_n[m^D(\hat{s}, \hat{\gamma})] - E[m^D(s,\gamma)] &= E_n[m^D(\hat{s}, \hat{\gamma}) - E[m^D(\hat{s},\hat{\gamma})]] + E[m^D(\hat{s}, \hat{\gamma}) - m^D(s,\gamma)] \\
&=n^{-1/2}\mathbb{G}_n(m^D(\hat{s},\hat{\gamma}))  + n^{-1/2}\sqrt{n} E[m^D(\hat{s},\hat{\gamma}) - m^D(s,\gamma)] \\
&=n^{-1/2}\mathbb{G}_n(m^D(s,\gamma)) - n^{-1/2} \sqrt{n} E[Ds(X) X]^T (\hat{\gamma} - \gamma) + o_p(1) \\
&=n^{-1/2}O_p(1) + n^{-1/2}O_p(1) + o_p(1) \\
&=o_p(1)
\end{align*}
The third line uses the conditions stated in the Lemma. For the fourth, $\mathbb{G}_n(m^D(s,\gamma))$ is $O_p(1)$ by the Lindeberg-Levy CLT, and $\sqrt{n} (\hat{\gamma} - \gamma)$ is $O_p(1)$ by the Lindeberg-Feller CLT. 

\subsection{Proof of Theorem \ref{theorem:oracle variance}}

The quadratic term in the numerator of \eqref{eq:standard error estimator} can be expanded as
\begin{equation*}
    \frac{\sum_{i = 1}^n\hat{e}_{Zi}^2(\hat{e}_{Yi}\hat{s}(X_i) - (\sum_{i = 1}^n \hat{e}_{Yi}\hat{s}(X_i)X_i / n)^T(\sum_{i = 1}^n X_iX_i^T / n)^{-1}X_i)^2}{n} = \mathcal{C}_1 + \mathcal{C}_2 + \mathcal{C}_3 
\end{equation*}
\begin{align*}
    &\mathcal{C}_1 = E_n[(\hat{e}_Y\hat{s}(X)\hat{e}_Z)^2] \\
    &\mathcal{C}_2 = E_n[\hat{e}_Y\hat{s}(X)X]^T E_n[XX^T]^{-1}E_n[\hat{e}_Y\hat{s}(X) X\hat{e}_Z^2] \\
    &\mathcal{C}_3 =  E_n[\hat{e}_Y\hat{s}(X)X]^TE_n[XX^T]^{-1}E_n[XX^T\hat{e}_Z^2]E_n[XX^T]^{-1}E_n[\hat{e}_Y\hat{s}(X)X] 
\end{align*}
By the law of large numbers, $E_n[XX^T]$ converges in probability to $\Sigma_X$. Lemmas \ref{lemma:variance numerator term 1} - \ref{lemma:variance numerator term 4} establish that $E_n[(\hat{e}_Y\hat{s}(X)\hat{e}_Z)^2]$, $E_n[\hat{e}_Y\hat{s}(X)X]$, $E_n[\hat{e}_Y\hat{s}(X) X\hat{e}_Z^2]$, and $E_n[XX^T\hat{e}_Z^2]$ are consistent estimators of $E[(e_Ys(X)e_Z)^2]$, $E[e_Ys(X)X]$, $E[e_Ys(X) Xe_Z^2]$, and $E[XX^Te_Z^2]$. Consistency of the numerator as a whole follows by the continuous mapping theorem. For the denominator of \eqref{eq:standard error estimator}, Lemma \ref{lemma:denominator convergence} establishes the consistency of $\sum_{i = 1}^n D_i\hat{s}(X_i)\hat{e}_{Zi} / n$, and the continuous mapping theorem then gives consistency of $(\sum_{i = 1}^n D_i\hat{s}(X_i)\hat{e}_{Zi} / n)^{-1}$.

\begin{lemma}\label{lemma:variance uniform GC} Suppose that Assumption \ref{assumption:estimator regularity conditions} holds. The following are P-Glivenko-Cantelli classes of functions,
    \begin{align*}
        &\mathcal{F} \coloneqq \{y - \tau_r d:\tau_r \in \mathcal{T}_r \} \\
        &\mathcal{G} \coloneqq \{z - x^T\gamma:\gamma \in \Gamma\}.
    \end{align*}
\end{lemma}    

I first establish envelope functions for both function classes. As $\mathcal{T}_r$ is bounded, $|Y - \tau_r D| \leq |Y| + C$, and $F = |Y| + C$ is an envelope for $\mathcal{F}$. For $\mathcal{G}$, as $\Gamma$ is bounded, $|Z - X^T\gamma| \leq 1 + ||X||C$, and $G = 1 + ||X||C$ is an envelope.  By Assumption \ref{assumption:estimator regularity conditions}, $E[|Y|]$ and $E[||X||]$ are finite. 

$\mathcal{F}$ and $\mathcal{G}$ are both finite dimensional vector spaces, and thus VC-subgraph class by Lemma 2.6.16 of \citet{vandervaart2023}. The result follows by Theorem 2.8.1 of \citet{vandervaart2023}.

\begin{lemma}\label{lemma:variance numerator term 1}
    Suppose that Assumptions \ref{assumption:LATE identifying assumptions} -  \ref{assumption:margin condition} and Assumptions \ref{assumption:estimator regularity conditions} - \ref{assumption:variance regularity conditions} hold.
    \begin{equation*}
         E_n[(\hat{e}_Y\hat{s}(X)\hat{e}_Z)^2] =  E[(e_Ys(X)e_Z)^2] + o_p(1)
    \end{equation*}
\end{lemma}

Trivially,
\begin{equation*}
    E_n[(\hat{e}_Y\hat{s}(X)\hat{e}_Z)^2] -  E[(e_Ys(X)e_Z)^2] = E_n[(\hat{e}_Y\hat{e}_Z)^2] - E[(\hat{e}_Y\hat{e}_Z)^2] + E[(\hat{e}_Y\hat{e}_Z)^2] - E[(e_Ye_Z)^2]. 
\end{equation*}

$E_n[(\hat{e}_Y\hat{e}_Z)^2] - E[(\hat{e}_Y\hat{e}_Z)^2]$ is $o_p(1)$ by Lemma \ref{lemma:variance uniform GC} and Theorem 2.10.5 of \citet{vandervaart2023}. The other term can be decomposed as
\begin{align*}
    E[(\hat{e}_Y\hat{e}_Z)^2] - E[(e_Ye_Z)^2] 
    &= E[\hat{e}_Y^2(\hat{e}_Z^2 - e_Z^2)] + E[(\hat{e}_Y^2 - e_Y^2) e_Z^2], 
\end{align*}
with
\begin{align*} 
    |E[\hat{e}_Y^2(\hat{e}_Z^2 - e_Z^2)]| &= |2E[\hat{e}_Y^2 e_Z (\hat{e}_Z - e_Z)] + E[\hat{e}_Y^2 (\hat{e}_Z - e_Z)^2]| \\
    &\leq 2E[\hat{e}_Y^2 |\hat{e}_Z - e_Z|] + E[\hat{e}_Y^2 (\hat{e}_Z - e_Z)^2] \\
    &\leq 2E[\hat{e}_Y^2 ||X||]\cdot||\hat{\gamma} - \gamma|| + E[\hat{e}_Y^2 ||X||^2]\cdot||\hat{\gamma} - \gamma||^2 \\
    &\leq 2(2E[Y^2 ||X||] + CE[||X||])\cdot||\hat{\gamma} - \gamma|| + (2E[Y^2 ||X||^2] + CE[||X||]^2)\cdot||\hat{\gamma} - \gamma||^2\\
    &=C||\hat{\gamma} - \gamma|| + C||\hat{\gamma} - \gamma||^2 \\
    &=o_p(1) + o_p(1)
\end{align*}
The second line holds by the triangle inequality, and as $e_Z$ is bounded in magnitude by 1. The third line uses $\hat{e}_z - e_z = X^T(\gamma - \hat{\gamma})$. For the fourth line, $\hat{e}_Y^2 \leq 2(Y^2 + \hat{\tau}_f^2D^2)$, which is bounded in magnitude by $2(Y^2 + C)$. The fifth line uses Assumption \ref{assumption:variance regularity conditions}. 

Finally, 
\begin{align*}
    |E[(\hat{e}_Y^2 - e_Y^2) e_Z^2]| &\leq E[|\hat{e}_Y^2 - e_Y^2|] \\
    &\leq 2E[|YD|]|\tau_r - \hat{\tau}_f| + E[D^2]|\hat{\tau}_f - \tau_r|^2 \\
     &\leq 2E[|Y|]|\tau_r - \hat{\tau}_f)| + |\hat{\tau}_f - \tau_r|^2 \\
     &= C|\tau_r - \hat{\tau}_f)| + |\hat{\tau}_f - \tau_r|^2  \\
    &=o_p(1) + o_p(1)
\end{align*}
The first line holds by the triangle inequality and as $|e_Z| \leq 1$. The third holds by Assumption \ref{assumption:estimator regularity conditions} and as $D$ is binary.  

\begin{lemma}\label{lemma:variance numerator term 2}
    Suppose that Assumptions \ref{assumption:LATE identifying assumptions} -  \ref{assumption:margin condition} and Assumptions \ref{assumption:estimator regularity conditions} - \ref{assumption:variance regularity conditions} hold.
    \begin{equation*}
         E_n[\hat{e}_Y\hat{s}(X)X] =  E[e_Ys(X)X] + o_p(1)
    \end{equation*}
\end{lemma}

Write 
\begin{equation*}
    E_n[\hat{e}_Y\hat{s}(X)X] -  E[e_Ys(X)X]= E_n[\hat{e}_Y\hat{s}(X)X] - E[\hat{e}_Y\hat{s}(X)X] + E[(\hat{e}_Y\hat{s}(X) - e_Ys(X))X].
\end{equation*}
The first term is $o_p(1)$ by Lemma \ref{lemma:variance uniform GC}, Assumption \ref{assumption:VC class} and Theorem 2.10.5 of \citet{vandervaart2023}. For the second, 
\begin{align*}
    ||E[(\hat{e}_Y\hat{s}(X) - e_Ys(X))X]|| 
    &\leq E[||\hat{s}(X)(\hat{e}_Y - e_Y)X||] + E[||e_Y(\hat{s}(X) - s(X))X||] \\
    &\leq  ||\tau_r - \hat{\tau}_f|| E[||X||] + E[\mathbbm{1}\{\hat{s}(X) \neq s(X)\}||e_Y X||] \\
    &\leq C ||\tau_r - \hat{\tau_r}|| + CE[\mathbbm{1}\{|\Delta p| \leq 2||\hat{p} - p||_{\infty}\}(||YX|| + C||X||)] \\
    &\leq C ||\tau_r - \hat{\tau_r}|| + C||\hat{p} - p||_{\infty}^{\zeta} \\
    &=o_p(1) + o_p(1).
\end{align*}
To obtain the fourth inequality, invoke Assumption \ref{assumption:margin condition} and Assumption \ref{assumption:variance regularity conditions}.

\begin{lemma}\label{lemma:variance numerator term 3}
    Suppose that Assumptions \ref{assumption:LATE identifying assumptions} -  \ref{assumption:margin condition} and Assumptions \ref{assumption:estimator regularity conditions} - \ref{assumption:variance regularity conditions} hold.
    \begin{equation*}
       E_n[\hat{e}_Y\hat{s}(X) X\hat{e}_Z^2]  =  E[e_Ys(X) Xe_Z^2]  + o_p(1)
    \end{equation*}
\end{lemma}

Write 
\begin{multline*}
    E_n[\hat{e}_Y\hat{s}(X) X\hat{e}_Z^2]  -  E[e_Ys(X) Xe_Z^2] = E_n[\hat{e}_Y\hat{s}(X) X\hat{e}_Z^2] - E[\hat{e}_Y\hat{s}(X) X\hat{e}_Z^2] \\ + E[\hat{e}_Y\hat{s}(X) X\hat{e}_Z^2]  - E[e_Ys(X) Xe_Z^2].
\end{multline*}

By an identical argument to Lemma \ref{lemma:variance numerator term 2}, the first term is $o_p(1)$. Turning to the second, 
\begin{equation*}
     ||E[\hat{e}_Y\hat{s}(X)X\hat{e}_Z^2] - E[e_Ys(X)Xe_Z^2]|| \leq ||E[\hat{e}_Y \hat{s}(X) X (\hat{e}_Z^2 - e_Z^2)]|| + ||E[(\hat{e}_Y\hat{s}(X) -e_Y s(X))Xe_Z^2]||. 
\end{equation*}
Here
\begin{align*}
    ||E[\hat{e}_Y\hat{s}(X)X(\hat{e}_Z^2 - e_Z^2)]|| &\leq E[||\hat{e}_YX(2(\hat{e}_Z - e_Z) + (\hat{e}_Z - e_Z)^2)||] \\
    &\leq 2 E[||\hat{e}_Y|| \cdot||X||^2 ]\cdot||\gamma - \hat{\gamma}|| +E[||\hat{e}_Y|| \cdot ||X||^3]\cdot||\gamma - \hat{\gamma}||^2\\
    &\leq 2 E[(|Y| + C) \cdot||X||^2 ]\cdot||\gamma - \hat{\gamma}|| +E[(|Y| + C) \cdot ||X||^3]\cdot||\gamma - \hat{\gamma}||^2\\
    &\leq C\cdot||\gamma - \hat{\gamma}|| + C\cdot||\gamma - \hat{\gamma}||^2 \\
    &=o_p(1) + o_p(1),
\end{align*}
where the fourth inequality holds by Assumption \ref{assumption:variance regularity conditions}. Finally,
\begin{align*}
    ||E[(\hat{e}_Y\hat{s}(X) -e_Y s(X))Xe_Z^2]|| &\leq ||E[\hat{s}(X)(\hat{e}_Y -e_Y)Xe_Z^2]||  + ||E[e_Y(\hat{s}(X) - s(X))Xe_Z^2]|| \\
    &\leq E[||\hat{e}_Y -e_Y||\cdot||X||]  + E[||e_Y||\cdot ||\hat{s}(X) - s(X)|| \cdot ||X||] \\
    &\leq E[||X||]\cdot||\hat{\tau}_f - \tau_r|| + E[(|Y| + C)\mathbbm{1}\{\hat{s}(X) \neq s(X)\} \cdot ||X||] \\
    &\leq C ||\hat{\tau}_f - \tau_r|| + C\Pr(|\Delta p| \leq 2 ||\hat{p} - p||_{\infty}) \\
    &\leq C ||\hat{\tau}_f - \tau_r|| + C ||\hat{p} - p||_{\infty}^{\zeta} \\
    &=o_p(1) + o_p(1)
\end{align*}
The second inequality holds as $e_Z$ is bounded in magnitude by 1. The fourth uses Assumption \ref{assumption:variance regularity conditions}. The fifth invokes Assumption \ref{assumption:margin condition}.

\begin{lemma}\label{lemma:variance numerator term 4}
    Suppose that Assumptions \ref{assumption:LATE identifying assumptions} -  \ref{assumption:margin condition} and Assumptions \ref{assumption:estimator regularity conditions} - \ref{assumption:variance regularity conditions} hold.
    \begin{equation*}
      E_n[XX^T\hat{e}_Z^2]  =  E[XX^Te_Z^2]  + o_p(1)
    \end{equation*}
\end{lemma}

Proceeding as in the previous Lemmas,
\begin{equation*}
    E_n[XX^T\hat{e}_Z^2]  -  E[XX^Te_Z^2] =  E_n[XX^T\hat{e}_Z^2]  - E[XX^T\hat{e}_Z^2] + E[XX^T\hat{e}_Z^2] -  E[XX^Te_Z^2]
\end{equation*}
The first term is $o_p(1)$ by Lemma \ref{lemma:variance uniform GC}, Assumption \ref{assumption:variance regularity conditions}, and Theorem 2.10.5 of \citet{vandervaart2023}. For the second term, 
\begin{align*}
    E[(\hat{e}_Z^2 - e_Z^2) XX^T] 
    &= 2E[e_z(\hat{e}_Z - e_Z) XX^T] + E[(\hat{e}_Z - e_Z)^2 XX^T] \\
    &=2E[e_z X^T(\gamma - \hat{\gamma})XX^T] + E[(X^T(\gamma - \hat{\gamma}))^2 XX^T] \\
    &=E[(X^T(\gamma - \hat{\gamma}))^2 XX^T].
\end{align*}
The final equality holds as $E[e_Z|X] = 0$. Using the Frobenius norm, 
\begin{align*}
    ||E[(X^T(\gamma - \hat{\gamma}))^2 XX^T]||_{\mathcal{F}} &\leq E[||(X^T(\gamma - \hat{\gamma}))^2 XX^T||_{\mathcal{F}}] \\
    &\leq E[(X^T(\gamma - \hat{\gamma}))^2\cdot ||XX^T||_{\mathcal{F}}] \\
    &= E[(X^T(\gamma - \hat{\gamma}))^2\cdot ||X||^2] \\
    &\leq E[||X||^4]||\hat{\gamma} - \gamma|| \\
    &= C||\hat{\gamma} - \gamma|| \\
    &=o_p(1).
\end{align*}
The second line holds by the triangle inequality, and because $X^T(\gamma - \hat{\gamma})$ is a scalar. For the third line, $||XX^T||_{\mathcal{F}} = \sqrt{\text{trace}(XX^TXX^T)} = \sqrt{\text{trace}(X^TXX^TX)}= ||X||^2$. The fifth line holds by Assumption \ref{assumption:variance regularity conditions}. 

\subsection{Proof of Theorem \ref{theorem:general reordered IV}}

To prove Theorem \ref{theorem:general reordered IV}, I first show that Assumption \ref{assumption: propensity score functional form} generates a class of $s(X)$ functions which satisfy Assumption \ref{assumption:VC class}. Under Assumption \ref{assumption: propensity score functional form}, 
\begin{equation*}
     \mathcal{S} \coloneqq \{s(X) = 1 - 2\mathbbm{1}\{-X^T\delta > 0\}:\delta \in \mathcal{D}\}.
\end{equation*}
 The class of functions $\mathcal{F} \coloneqq \{-X^T\delta:\delta \in \mathcal{D} \}$ is a finite dimensional vector space, which is a VC-subgraph class by Lemma 2.6.16 of \citet{vandervaart2023}. By Lemma 2.6.20 (iii), (v) and (vi) of \citet{vandervaart2023}, passing $\mathcal{F}$ through an indicator function with threshold zero, adding a fixed function, and multiplying by a fixed function preserve this property. I thus conclude that $\mathcal{S}$ is a VC-subgraph class.  

For the asymptotic distribution, Lemmas \ref{lemma:semiparametric mean value expansions} and \ref{lemma:semiparametric empirical processes} show that the results of Lemmas \ref{lemma:mean value expansions} and \ref{lemma:empirical processes} hold with Assumptions \ref{assumption: propensity score functional form} and \ref{assumption: not uniform convergence} replacing Assumption \ref{assumption:propensity score uniform convergence}. The results of Lemmas \ref{lemma:oracle empirical processes},  \ref{lemma:stochastic equicontinuity} and \ref{lemma:denominator convergence} do not directly rely on Assumption \ref{assumption:propensity score uniform convergence}, nor does the main body of the proof of Theorem \ref{theorem:estimator asymptotic normality}. Hence, Theorem \ref{theorem:general reordered IV} can be shown by the same argument with the new lemmas replacing the old.  

For the consistency of the estimated standard error, only Lemmas \ref{lemma:variance numerator term 2} and \ref{lemma:variance numerator term 3} require modification. In particular, the term $E[\mathbbm{1}\{\hat{s}(X) \neq s(X)\}||e_Y X||]$ appears in both lemmas. We have
\begin{align*}
    E[\mathbbm{1}\{\hat{s}(X) \neq s(X)\}||e_Y X||] &\leq E[\mathbbm{1}\{|X^T\delta|\leq |X^T(\hat{\delta} - \delta)|\}(|Y| + \tau_r)||X||],
\end{align*}
Notice that
\begin{equation*}
    [\mathbbm{1}\{|X^T\delta|\leq |X^T(\hat{\delta} - \delta)|\}(|Y| + \tau_r)||X|| \leq (|Y| + \tau_r)||X||
\end{equation*}
and $E[(|Y| + \tau_r)||X||] < \infty$ by Assumption \ref{assumption:estimator regularity conditions} (v).
Assumption \ref{assumption: not uniform convergence} (i) implies that $\hat{\delta} - \delta = o_p(1)$. Assumption \ref{assumption:estimator regularity conditions} and a uniform bound argument give that $\mathbbm{1}\{|X^T\delta|\leq |X^T(\hat{\delta} - \delta)|\}(|Y| + \tau_r)||X|| = o_p(1)$. The dominated convergence theorem then gives the final result.

\begin{lemma}\label{lemma:semiparametric mean value expansions} Suppose that Assumptions \ref{assumption:LATE identifying assumptions}, \ref{Kolesar restrictions}, \ref{assumption:margin condition} - \ref{assumption: not uniform convergence} and \ref{assumption:estimator regularity conditions} hold.
\begin{enumerate}[(i)]
 \item $  \sqrt{n} E[m^{e_Y}(\hat{s}, \hat{\gamma}) - m^{e_Y}(s, \gamma)] = -\sqrt{n}E[e_Ys(X)X]^T(\hat{\gamma} - \gamma) + o_p(1)$
    \item $\sqrt{n} E[m^D(\hat{s}, \hat{\gamma}) -m^D(s, \gamma)])  = -\sqrt{n} E[Ds(X) X]^T (\hat{\gamma} - \gamma) + o_p(1)$
\end{enumerate}
\end{lemma}

Let $\xi_n$ be a sequence of positive constants that grows at rate $1/4$. For claim (i), proceed as in Lemma \ref{lemma:mean value expansions}, obtaining the same decomposition and defining $\mathcal{A}_1$ and $\mathcal{A}_2$ identically. I verify that $\sqrt{n}\mathcal{A}_1$ and $\sqrt{n}\mathcal{A}_2$ are still $o_p(1)$. For $\mathcal{A}_1$, 
\begin{align*}
    |\mathcal{A}_1| &\leq E[(|Y| + |\tau_r|D)\mathbbm{1}\{\hat{s}(X) \neq s(X)\} |X^T(\hat{\gamma} - \gamma)|] \\
    &\leq E[(|Y| + |\tau_r|)\mathbbm{1}\{|x^T\delta| \leq |x^T(\hat{\delta} - \delta)|\} ||x||]\cdot||\hat{\gamma} - \gamma||\\
    %   &\leq E[(|Y| + |\tau_r|)\mathbbm{1}\{|x^T\delta| \leq ||x||\cdot ||\hat{\delta} - \delta||\}
    % ||x||]\cdot||\hat{\gamma} - \gamma|| \\
    &\leq E[(|Y| + |\tau_r|)\mathbbm{1}\{|\Delta p| \leq C ||x||\cdot ||\hat{\delta} - \delta||\}
    ||x||]\cdot||\hat{\gamma} - \gamma|| \\
    &\leq C E[\mathbbm{1}\{|\Delta p| \leq C \cdot ||x||\cdot ||\hat{\delta} - \delta||\}] \cdot||\hat{\gamma} - \gamma|| \\
    &\leq C \left(\Pr(|\Delta p| \leq C \cdot \xi_n \cdot ||\hat{\delta} - \delta||\}) + \Pr(||x|| > \xi_n)  \right)\cdot||\hat{\gamma} - \gamma||\\
    &\leq C  \left((\xi_n \cdot ||\hat{\delta} - \delta||\})^{\zeta} + \Pr(||x|| > \xi_n)  \right)\cdot||\hat{\gamma} - \gamma||\\
   %  &\leq \left(\xi_n \cdot E[(|Y| + |\tau_r|)\mathbbm{1}\{|x^T\delta| \leq C \cdot \xi_n \cdot ||\hat{\delta} - \delta||\}
   %  ] + E[(|Y| + |\tau_r|)\mathbbm{1}\{||x||\geq \xi_n\}||x||
   %  ] \right)\cdot||\hat{\gamma} - \gamma||\\
   %   &\leq  \left(C\cdot\xi_n \cdot \Pr(|\Delta p| \leq C \cdot\xi_n \cdot ||\hat{\delta} - \delta||\}
   %  ) +E[(|Y| + |\tau_r|)\mathbbm{1}\{||x||\geq \xi_n\}||x||
   %  ]\right)\cdot||\hat{\gamma} - \gamma||\\
   %   &\leq \left(C \cdot \xi_n^{1 + \zeta} ||\hat{\delta} - \delta||^{\zeta}
   % + E[(|Y| + |\tau_r|)\mathbbm{1}\{||x||\geq \xi_n\}||x||
   %  ]\right) \cdot ||\hat{\gamma} - \gamma||\\
    &=O_p(n^{-1/2 - \zeta / 4}) + o_p(n^{-1/2}).
\end{align*}
The fourth inequality uses Assumption \ref{assumption:estimator regularity conditions} (vi) and the law of iterated expectations. The fifth inequality uses the union bound. For the final line, as $||x||$ is measurable, $\Pr(||x||>\xi_n)$ is $o(1)$. As $\zeta > 0$, $\sqrt{n}\mathcal{A}_1 = o_p(1)$. 

For $\mathcal{A}_2$, 
\begin{align*}
    |\mathcal{A}_2| &\leq CE[\mathbbm{1}\{\hat{s}(x) \neq s(x)\}|\Delta p(x)|(|\tau(x)| + |\tau_r|)] \\
    &\leq C E[\mathbbm{1}\{|x^T\delta| \leq |x^T(\hat{\delta} - \delta)|\} |\Delta p(x)|(|\tau(x)| + |\tau_r|)] \\
    &\leq C E[\mathbbm{1}\{|\Delta p| \leq C\cdot||x||\cdot ||\hat{\delta} - \delta||\}|\Delta p(x)|(|\tau(x)| + |\tau_r|)]\\
     &\leq C E[\mathbbm{1}\{|\Delta p| \leq C\cdot||x||\cdot ||\hat{\delta} - \delta||\}\cdot ||x||(|\tau(x)| + |\tau_r|)] \cdot ||\hat{\delta} - \delta||\\
     &\leq C \Pr(|\Delta p| \leq C\cdot||x||\cdot ||\hat{\delta} - \delta||) \cdot ||\hat{\delta} - \delta||\\
     &\leq C \left(\Pr(|\Delta p| \leq C\cdot \xi_n \cdot ||\hat{\delta} - \delta||) + \Pr(||x|| > \xi_n)\right) \cdot ||\hat{\delta} - \delta||\\
     &\leq C \left((\xi_n \cdot ||\hat{\delta} - \delta||)^{\zeta} + \Pr(||x|| > \xi_n)\right) \cdot ||\hat{\delta} - \delta||\\
    %  &\leq C\left( E[\mathbbm{1}\{|\Delta p| \leq C\cdot\xi_n\cdot ||\hat{\delta} - \delta||\}(|\tau(x)| + |\tau_r|)] \cdot \xi_n  + E[\mathbbm{1}\{||x|| \geq \xi_n\}\cdot ||x||\cdot(|\tau(x)| + |\tau_r|)] \right)\cdot ||\hat{\delta} - \delta||\\
    % &\leq C (\xi_n ||\hat{\delta} - \delta||)^{(1 + \zeta) / 2} + E[\mathbbm{1}\{||x|| \geq \xi_n\}\cdot ||x||(|\tau(x)| + |\tau_r|)]) ||\hat{\delta} - \delta||\\
    &=O_p(n^{-1/2 - \zeta/4}) + o_p(n^{-1/2}).
\end{align*}
The fifth inequality holds by Assumption \ref{assumption: not uniform convergence} (iii), Assumption \ref{assumption:estimator regularity conditions} (vi), and the law of iterated expectations. This implies $\sqrt{n}\mathcal{A}_2 = o_p(1)$. The proof of claim (ii) follows its proof in Lemma \ref{lemma:mean value expansions} with the same additional steps as above. 

\begin{lemma}\label{lemma:semiparametric empirical processes}
Suppose that Assumptions \ref{assumption:LATE identifying assumptions}, \ref{Kolesar restrictions}, \ref{assumption:margin condition} - \ref{assumption: not uniform convergence} and \ref{assumption:estimator regularity conditions} hold.
\begin{enumerate}[(i)]
 \item $ \mathbb{G}_n(m^{e_Y}(\hat{s}, \hat{\gamma})) = \mathbb{G}_n(m^{e_Y}(s, \gamma)) + o_p(1)$
    \item $\mathbb{G}_n(m^D(\hat{s}, \hat{\gamma})) = \mathbb{G}_n(m^D(s, \gamma)) + o_p(1)$ 
\end{enumerate}
\end{lemma}

For claim (i), consider $E[(m^{e_Y}(\hat{s}, \hat{\gamma}) -  m^{e_Y}(s, \gamma))^2]$. Repeating the steps of Lemma \ref{lemma:empirical processes}, the only term that must be dealt with differently is $ CE\left[(Y^2 + \tau_r^{2})\mathbbm{1}\{\hat{s}(X) \neq  s(X)\}\right]$. I show that this remains $o_p(1)$ under the new assumptions. Let $\xi_n$ be an increasing sequence of positive constants
\begin{align*}
 CE\left[(Y^2 + \tau_r^{2})\mathbbm{1}\{\hat{s}(X) \neq  s(X)\}\right]  &\leq  E\left[(Y^2 + \tau_r^{2})\mathbbm{1}\{|x^T\delta| \leq |x^T(\hat{\delta} - \delta)|\}\right] \\
    &= E\left[(Y^2 + \tau_r^{2})\mathbbm{1}\{|x^T\delta| \leq |x^T(\hat{\delta} - \delta)|, |\Delta p| \leq  C|x^T\delta|\}\right] \\
    &\leq E\left[(Y^2 + \tau_r^{2})\mathbbm{1}\{|\Delta p| \leq C||x||\cdot ||\hat{\delta} - \delta||\}\right] \\
    &\leq C \Pr(|\Delta p| \leq C ||x||\cdot||\hat{\delta} - \delta||) \\
    &\leq C \Pr(|\Delta p| \leq C \xi_n \cdot||\hat{\delta} - \delta||) + \Pr(||x|| > \xi_n) \\
    &\leq C ||\hat{\delta} - \delta||^\zeta + \Pr(C \xi_n ||\hat{\delta} - \delta|| > \eta) + \Pr(||x|| > \xi_n) 
\end{align*}
The third line uses Assumption \ref{assumption: not uniform convergence} (ii), and the fourth line uses Assumption \ref{assumption:estimator regularity conditions}. In the final line, $\eta$ is as defined in Assumption \ref{assumption:margin condition}. Under Assumption \ref{assumption: not uniform convergence}, $||\hat{\delta} - \delta|| = O_p(n^{-1/2})$. This implies that, with $\zeta >0$, the first term is $o_p(1)$. Furthermore, we can construct $\xi_n$ such that $\xi_n \rightarrow \infty$ and $\xi_n||\hat{\delta} - \delta|| = o_p(1)$. Such a choice renders the last two terms $o(1)$. It follows that $E\left[\mathbbm{1}\{\hat{s}(X) \neq  s(X)\}\left(D(Z - X^T\gamma) \right)^2\right] = o_p(1)$. The proof can then proceed as in Lemma \ref{lemma:empirical processes}. The argument for claim (ii) is identical. 

\section{Monte Carlo Calibration Details}\label{sec:monte carlo calibration details}

Parameter values are set as follows. As described in Section \ref{sec:monte carlo}, $\delta_0$ and $||\delta_1||$ are set to match the population shares of compliers and defiers. Given $\delta_0$ and $||\delta_1||$, $\frac{\beta_1^T\delta_1}{||\delta_1||^2}\tau_{x}$ and $(E[U(1)V] -E[U(0)V])\tau_u$ are chosen to fix $\tau_r$. Note that $\tau_{x}$ and $\tau_{u}$ are determined by $\delta_0$ and $||\delta_1||$. Hence, I use $\tau_r$ to fix $\frac{\beta_1^T\delta_1}{||\delta_1||^2}$ and $(E[U(1)V] -E[U(0)V])$.

The remaining parameter values are determined as follows. As $X$ is normally distributed with mean zero, the vector $(X_1^T\delta_1,X_1^T\beta_1)$ is so too. Rather than fix $\delta_1$ and $\beta_1$, I hold this distribution fixed. To fix the covariance matrix, I require an additional condition, so I set $\frac{\beta_1^T\delta_1}{||\beta_1||\cdot||\delta_1||}$ at $-0.5$. In each simulation, I draw $\delta_1$ and $\beta_1$ such that the population covariance matrix satisfies these conditions.

Finally, I require the covariance matrix for $(U(1),U(0), V)$. The value of $E[U(1)V] - E[U(0)V]$ provides one restriction, and the variance of $V$ is normalised to one without loss of generality. Beyond this, I impose that the correlation between $U(1)$ and $V$ is $-0.5$, the correlation between $U(0)$ and $V$ is $0.5$, the correlation between $U(0)$ and $U(1)$ is $-0.25$, and that the variances of $U(0)$ and $U(1)$ are equal. Under these restrictions, the variances of $U(0)$ and $U(1)$ are adjusted to attain the desired $\tau_r$.

In the design with no defiers, I require an additional condition to fix the variance of $X_1^T\beta_1$. I fix this to 1. 

\end{appendix}

\end{document}